\documentclass[english,a4paper,cleveref, nolineno,thm-restate]{socg-lipics-v2021}
\hideLIPIcs
\usepackage{graphicx}
\graphicspath{{./figures/}}
\usepackage{amsmath}
\usepackage{amssymb}
\usepackage{amsfonts}
\usepackage{bbm}
\usepackage[utf8]{inputenc}
\usepackage[dvipsnames]{xcolor}
\usepackage{tikz-cd}
\tikzcdset{scale cd/.style={every label/.append style={scale=#1},
    cells={nodes={scale=#1}}}}
\usepackage{xcolor}
\usepackage{quiver}
\usepackage{float}
\usepackage{pgf}
\usepackage{scalerel}
\usepackage{algorithm}
\usepackage{algpseudocode}
\usepackage{graphbox}
\usepackage{graphicx}
\usepackage{multirow}
\usepackage{thmtools}
\usepackage{mathtools}
\usepackage{booktabs}
\usepackage{caption}
\usepackage{subcaption}

\crefname{figure}{Fig.}{Figs.}
\crefname{section}{Sec.}{Secs.}
\crefname{subsection}{{Sec.}}{{Secs.}}
\crefname{subsubsection}{{Sec.}}{{Sec.s}}
\crefname{appendix}{App.}{Apps.}
\crefname{equation}{{Eqn.}}{{Eqns.}}
\crefname{remark}{{Remark}}{{Remarks}}
\crefname{theorem}{{Thm.}}{{Thms.}}
\crefname{definition}{{Defn.}}{{Defns.}}
\crefname{lemma}{{Lem.}}{{Lems.}}
\crefname{proposition}{{Prop.}}{{Props.}}
\crefname{corollary}{Corollary}{Corollaries}
\crefname{table}{{Table}}{{Tables}}
\crefname{algorithm}{{Alg.}}{{Algs.}}

\hypersetup{
    colorlinks=true,
    linkcolor=blue,
    filecolor=black,      
    urlcolor=blue,
    citecolor = blue,
}

\crefformat{problem}{P#2#1#3}

\newcommand{\R}{\mathbb{R}}

\newcommand{\X}{{\mathbb X}}
\newcommand{\Q}{\mathbb{Q}}

\newcommand{\Y}{{\mathbb Y}}

\newcommand{\cA}{\mathcal{A}}

\newcommand{\cU}{\mathcal{U}}

\newcommand{\Open}{\mathbf{Open}}
\newcommand{\Set}{\mathbf{Set}}

\makeatletter
\newcommand{\colim@}[2]{%
  \vtop{\m@th\ialign{##\cr
    \hfil$#1\operator@font colim$\hfil\cr
    \noalign{\nointerlineskip\kern1.5\ex@}#2\cr
    \noalign{\nointerlineskip\kern-\ex@}\cr}}%
}
\newcommand{\colim}{%
  \mathop{\mathpalette\colim@{\rightarrowfill@\textstyle}}\nmlimits@
}
\makeatother

\DeclarePairedDelimiter\abs{\lvert}{\rvert}

\renewcommand{\phi}{\varphi}

\renewcommand{\Im}{\mathrm{Im}}

\newcommand{\mycomment}[1]{}

\renewcommand{\phi}{\varphi}

\newcommand{\FD}{\mathrm{FD}}

\title{Constructing Functional Distortion Maps from Mapper Graph Interleavings
\thanks{This research was partially supported by National Science Foundation (NSF) grants CCF-2106578, DMS-2301361.}
}

\titlerunning{Constructing functional distortion maps}

\author{Ishika Ghosh}{Michigan State University, USA}{ghoshis3@msu.edu}{https://orcid.org/0000-0002-7901-5912}{}
\author{Elizabeth Munch}{Michigan State University, USA}{muncheli@msu.edu}{https://orcid.org/0000-0002-9459-9493}{}
\author{Sarah Percival}{University of New Mexico, USA}{spercival@unm.edu}{https://orcid.org/0000-0003-1024-4618}{}
\author{Bei Wang}{University of Utah, USA}{beiwang@sci.utah.edu}{https://orcid.org/0000-0002-9240-0700}{}

\date{}


\begin{document}
\maketitle

\begin{abstract}
The functional distortion distance compares two Reeb graphs through a pair of continuous maps, providing explicit point-to-point correspondences that support interpretable comparisons of graph-based topological summaries. Computing this distance is NP-hard, and, to our knowledge, no available implementation constructs such maps. Recent work computes interleavings between mapper graphs via integer linear programming, yielding maps from each graph to a smoothed version of the other. Building on these advances, we construct combinatorial \emph{functional distortion maps} directly between the original graphs from an $n$-interleaving and develop an algorithm to compute the distortion of a given map pair exactly. By constructing and evaluating specific map pairs, our approach provides explicit correspondences with precisely quantified distortion and computable upper bounds on the functional distortion distance. These tools support direct comparison and exploration of relationships between mapper graphs. We provide an implementation and a metro-map-style visualization of the maps, and evaluate on examples with known functional distortion distances.

\end{abstract}

\section{Introduction}
\label{sec:Intro}
The mapper algorithm \cite{Singh2007} extracts shape information from a space $\X$ by examining the connectivity (via clustering) of thickened level sets of a lens function $f \colon \X \to \R^n$. 
The one-skeleton of this construction, referred to as the \emph{mapper graph}, has been used to analyze data in fields ranging from cancer \cite{kibisi2026} to linguistics \cite{Rathore2023} to the evaluation of neural nets \cite{zhou2023comparing}.
Because mapper graphs provide a convenient topologically motivated visualization of high-dimensional data, comparisons between mapper graphs have led to novel insights in microbiology \cite{Chang2020}, neuroscience \cite{Zhang2023}, and plant science \cite{Percival2024,Palande2023}. 
Mapper graphs are a discretized version of Reeb graphs \cite{Reeb}, so methods for comparing them often come from discretizations of Reeb graph metrics, such as  the interleaving distance ($d_I$) \cite{deSilva2016}, 
the functional distortion distance ($d_{FD}$) \cite{Bauer2013},
and many others \cite{bollen2022reebgraphmetricsground,bauer2025tight}.
Distances defined directly on mapper graphs include the interleaving distance \cite{Botnan2020,chambers2023bounding,chambers2025towards}, optimal transport distances \cite{McCabe2018,zhou2023comparing}, and the Gromov--Wasserstein distance \cite{Oulhaj2025}.

Despite the usefulness of the mapper construction in practice, these metrics have seen limited use as nearly all of them are NP-hard \cite{bjerkevik2017computational,bjerkevik2020computing,Agarwal2018,FarahbakhshTouli2019}. 
Recent work has shown that a bound can be constructed for the interleaving distance between mapper graphs by optimizing an integer linear program (ILP) \cite{chambers2025towards} taking inspiration from measuring the loss of a non-commutative diagram \cite{chambers2023bounding,Robinson2020,Olave2026}.
While this bound comes from providing an explicit interleaving between the mapper graphs, these maps are actually between one mapper graph and a smoothing of the other, thus rendering them less useful for directly comparing the input graphs in practice. 
On the other hand, the functional distortion (FD) distance comes from measuring the quality of a pair of maps directly between the original input graphs. 
However, the ILP framework optimizes over discrete maps between the graphs, while FD maps must be continuous, so the framework does not directly extend to the FD distance.

In this paper, we adapt the construction of Bauer, Bjerkevik, and Fluhr~\cite{bauer2025tight} to mapper graphs on a grid of spacing $\delta$ (\cref{sec-construction}).
Their construction gives a proof of the upper bound in $d_R \leq d_{FD} \leq 3d_R$ for Reeb graphs~\cite{Bauer2015}, where $d_R$ denotes the Reeb interleaving distance.
Given an $n$-interleaving between $F$ and $G$, our algorithm constructs continuous maps $\Phi\colon |F|\to |G|$ and $\Psi\colon |G|\to |F|$ between their geometric realizations and guarantees that $\mathrm{FD}(\Phi,\Psi)\leq 3n\delta$.
We give an algorithm that computes the functional distortion of a given piecewise-linear map pair exactly, yielding an upper bound on $d_{FD}(|F|,|G|)$ (\cref{sec-compute_fd}), and analyze the running time of both algorithms (\cref{sec-pipeline-complexity}).
We use metro-map-style drawings to visualize these continuous maps.
We evaluate both algorithms on several pairs of mapper graphs, including examples with known functional distortion distances (\cref{sec-experiments}).
Our implementation is available in a GitHub Repo\footnote{\url{https://github.com/ishikaghosh2201/Mapper-Functional-Distortion}}.

\subsection{Related work}

Mapper graphs \cite{Singh2007} are well-established in the TDA toolkit. 
It has been shown that any graph can be constructed as the mapper graph of some input \cite{alvarado2024}. 
The choice of hyper-parameters directly affects the quality of the resulting mapper graph \cite{alvarado2025gmapper,chalapathi2021adaptive} although for this work we assume a fixed, uniform input cover. 
Further, variations of the mapper graph are extensive; these include temporal- \cite{Zhang2023}, ball- \cite{Dlotko2019}, and multi-scale mappers \cite{Dey2017}.

Any discussion of distances between mapper graphs starts with distances between Reeb graphs. 
The interleaving \cite{deSilva2016} and functional distortion \cite{Bauer2013} distances are the focus of this paper; additional options for Reeb graph comparison include 
the edit distance \cite{Bauer2016,DiFabio2014,DiFabio2012,DiFabio2016}, 
the functional contortion distance \cite{bauer2025tight}, variations of the Gromov--Wasserstein distance \cite{Chambers2025}, 
the bottleneck distance of the relevant persistence diagram \cite{Carriere2017},
and variations  \cite{Chambers2021}. 
The relationship between all of these is well-established \cite{Bauer2015,Bauer2020a,bauer2025tight}.
Careful consideration must be taken, however, when translating these distances between Reeb and mapper graphs due to the nuances of differences in the mathematical structures \cite{Oulhaj2025,Munch2016,Brown2020,Botnan2020, Carriere2017b,Bjerkevik2025,Carriere2018}.
The close connection with merge, contour, phylogenetic, and metric trees means that some of these distances have been studied in that setting as well; e.g.~interleavings \cite{Morozov2013,FarahbakhshTouli2019,Pegoraro2025,beurskens2023a,Beurskens2025}, 
labeled and decorated variants \cite{Munch2019,Gasparovic2024,Curry2022,Yan2019,Lan2024,Yan2021}, 
$\ell^p$ \cite{Cardona2021}, 
edit \cite{Sridharamurthy2018,Pegoraro2021a,Beketayev2014,Bollen2022},
Gromov--Hausdorff \cite{Agarwal2018}, 
Gromov--Wasserstein \cite{Wang2024}, 
and phylogenetics-focused versions \cite{Bogdanowicz2010,Bogdanowicz2012,Cardona2009, Markin2017}.

\section{Background} 
\label{sec:Bkgd}

We now present the necessary background required for the subsequent sections, largely following the terminology of \cite{chambers2023bounding, chambers2025towards}.
The proofs of the lemmas and propositions in this section appear in \cref{app-bkgd}.
Throughout, we use the height index, often denoted $i$ or $j$, to represent integer height values when working with combinatorial mapper graph constructions. 
However, in the continuous Reeb graph representations, these heights will represent $\delta i$ or $\delta j$ where $\delta$ controls the cover diameter. 
To emphasize that we are working with continuous heights, we often use t for the height index, so a vertex at height t lies at $t\delta$.

\subsection{Mapper Graph Interleaving via Integer Linear
Programming }
\label{ssec-interleaving_ilp}
In this section, we build the vocabulary to represent mapper graphs as cosheaves and $n$-interleaving maps between them as matrices. 
The input mapper graph is derived from a real-valued function on a compact topological space: $f\colon \X \rightarrow \R$.
We fix a grid with resolution $\delta > 0$ over $\mathbb{R}$ and assume $\Im(f) \subset [-\delta L, \delta L]$ for some $L > 0$.
Let $K$ be the resultant cell complex on $\R$ with vertices $\sigma_i = i\delta$ and edges $\tau_i = (i\delta, (i+1)\delta)$.
Let $\cU$ be the cover induced by $K$, consisting of $U_{\sigma_i} = ((i-1) \delta, (i+1)\delta)$ and $U_{\tau_i} = (i \delta, (i+1)\delta)$.
The open sets in $\cU$ are defined using the Alexandrov topology, following \cite{Barmak2011, chambers2023bounding}; the basic open sets in this topology are given by $S_\rho = \{ U \in \cU \mid U \subseteq U_\rho \}$ for each cell $\rho \in K$.
Explicitly, we can write down two types of basic open sets $S_{\sigma_i} = \{U_{\tau_{i-1}}, U_{\sigma_i}, U_{\tau_i}\}$ and $S_{\tau_i} = \{U_{\tau_i}\}$ corresponding to vertices and edges, respectively.
For an open set $S$, we write $|S| = \bigcup_{U \in S} U \subseteq \R$ for its geometric realization, so $|S_\rho| = U_\rho$ in either case.

Next, we define a thickening operation on open sets.
The \emph{$n$-thickening} $S^n$ is defined recursively by $S^1 = \{U: U \subseteq V$ for some V $\supseteq W, W \in S\}$ and $S^n = (S^{n-1})^1$.
An $n$-thickening widens the basic open sets by $n\delta$ on both sides, so we have: \[|S^n_{\sigma_i}| = ((i-n-1)\delta, (i+n+1)\delta) \text{ and } |S^n_{\tau_i}| = ((i-n)\delta, (i+n+1)\delta).\]
The \emph {mapper cosheaf} of $(\X, f)$ is a functor $F: \textbf{Open(S)} \rightarrow \textbf{Set}$ that maps every open set $S$ to the set of path-connected components of the preimage $F(S) = \pi_0f^{-1}(|S|)$, with maps $F[S \subseteq T] \colon F(S) \to F(T)$ induced by inclusion.
The resulting mapper graph, which is also denoted by $F$, has a vertex at height index $i$ for every element of $F(S_{\sigma_i})$ and an edge for every element of $F(S_{\tau_i})$ joining its images in $F(S_{\sigma_i})$  and $F(S_{\sigma_{i+1}})$. 
Hence, every edge joins two consecutive heights.
We assume throughout this paper that $F$ and $G$ are finite and connected.
For integers $a \leq b$, the \emph{slice} $F_{[a,b]}$ is the subgraph induced on the vertices with height in $[a,b]$. 
For a vertex $x \in [a, b]$, let $[x]_{[a,b]}$ be its connected component in $F_{[a,b]}$, which we identify with its vertex set.
For $n \geq 1$, denoting the path components of a space by $\pi_0$, the smoothed cosheaf has the following description in \cite{chambers2025towards}:
\begin{equation}\label{eq:smoothing}
F(S^n_{\sigma_i}) = \pi_0F_{[i-n, i+n]} \text{ and } F(S^n_{\tau_i}) = \pi_0F_{[i-n+1, i+n]}.
\end{equation}
As in \cite{chambers2023bounding}, the interleaving distance comparing two mappers in cosheaf form can be defined using thickening.
We write $F^n$ as the composition of two functors $F \circ ( - )^n\colon \Open(\cU) \to \Set$, so that $F^n(S) = F(S^n)$.  
An \emph{$n$-interleaving} is defined as a pair of natural transformations $\phi\colon F \Rightarrow G^n$ and $\psi\colon G \Rightarrow F^n$ given by set maps $\phi_S\colon F(S) \to G(S^n)$. 

\begin{definition}[\cite{chambers2023bounding}]
\label{def:interleavingDistance}
Let $F,G\colon\Open(\cU) \to \Set$ be cosheaves and $n \in \mathbb{Z}_{\geq 0}$. An \emph{$n$-interleaving} is a pair of natural transformations 
$\phi\colon F \Rightarrow G^n$
and 
$\psi\colon G \Rightarrow F^n$
such that 
\begin{equation*}
    \begin{tikzcd}[ampersand replacement=\&]
        F(S) 
            \ar[rr, "{F[S \subseteq S^{2n}]}"]   
            \ar[dr, "\phi_S"',violet] 
            \& \& F(S^{2n}) \& 
        \& F(S^n) \ar[dr]
            \ar[dr, "\phi_{S^{n}}",violet]
        \& \\
        \& G(S^n)\ar[ur, "\psi_{S^n}"', orange]  \& \& 
        G(S) 
            \ar[rr, "{G[S \subseteq S^{2n}]}"']
            \ar[ur, "\psi_{S}", orange]  
        \&\& G(S^{2n})
    \end{tikzcd}
\end{equation*} 
commute for all $S \in \Open(\cU)$.
The \emph{interleaving distance} is given by 
\begin{equation*}
    d_I(F,G) = \inf\{ n \geq 0 \mid \text{there exists an $n$-interleaving} \}, 
\end{equation*}
and is set to be $d_I(F,G) = \infty$ if there is no interleaving for any $n$.
\end{definition} 

The work of \cite{chambers2025towards} encodes the interleaving $(\varphi, \psi)$ between mappers $F$ and $G$ on basic open sets as binary block matrices, where each block corresponds to an integer function value.
Using this framework, natural transformations and the triangular interleaving diagrams can be expressed as matrix multiplication \cite[Table 1]{chambers2025towards}.
Treating the matrix entries of the interleaving $(\varphi, \psi)$ as variables generates an integer linear programming problem which decides whether an $n$-interleaving exists for a given $n$.
A search over the parameter $n$ gives an upper bound on $d_I$.
The implementation is available in \emph{ceREEBerus} \cite{cereeberus}, which provides the optimal upper bound $n$ along with an $n$-interleaving $(\varphi, \psi)$.

Intuitively, the interleaving provides us with a correspondence of vertices or edges of $F$ to some connected part of $G$ near their heights.
Letting $n \geq 1$, the interleaving sends a vertex $v$ of $F$ at height $i$ to $\varphi_{S_{\sigma_i}}(v)$, which is a vertex of the smoothed graph $G^n$ at height $i$.
By Equation \eqref{eq:smoothing}, a vertex of $G^n$ at height $i$ is a connected component of the slice $G_{[i-n,\,i+n]}$.
Hence $\varphi_{S_{\sigma_i}}(v)$ corresponds to a connected set of vertices of $G$, all of whose heights lie between $i-n$ and $i+n$.
We call this set of vertices the \emph{admissible set} of $v$ and denote it by $\cA_v \subseteq V(G)$.
Similarly, for an edge $e$ of $F$ from height $i$ to $i+1$, the image $\varphi_{S_{\tau_i}}(e)$ is an edge of $G^n$, that is, a connected component of the slice $G_{[i-n+1,\,i+n]}$, and we call its vertex set the admissible set $\cA_e \subseteq V(G)$ of $e$. The admissible sets $\cA_y, \cA_{e'} \subseteq V(F)$ of a vertex $y$ and an edge $e'$ of $G$ are defined in the same way using $\psi$.

\subsection{Functional Distortion Distance}
\label{ssec-func_dist}
The interleaving distance compares mapper graphs as cosheaves.
The \emph{functional distortion (FD) distance}, introduced by \cite{Bauer2013} for Reeb graphs, instead compares graphs as topological spaces through continuous maps.
To compute the FD distance between mapper graphs $F$ and $G$, we consider their geometric realizations, denoted $|F|$ and $|G|$, where every vertex is a node and every edge between heights $i$ and $i+1$ is a copy of the interval $[i\delta, (i+1)\delta]$ connected to its endpoints.
The vertex heights extend linearly along the edges to a continuous function $f: |F| \rightarrow \R$.
The pair $(|F|, f)$ can be considered as a Reeb graph (\cref{lem-realization}); hence, the definitions of \cite{Bauer2013} apply.
For an edge $e$, we write $e(h)$ for the point on $e$ at height $h$.
We first define the \emph{height} of a path $\pi$ from $p$ to $p'$ in $|F|$ as \[height(\pi) = \text{max}_{x\in \pi}f(x) - \text{min}_{x\in \pi}f(x)\] and $d_f (p, p')$ denotes the minimum height of a path from $p$ to $p'$.
This defines a metric on $|F|$, and $d_g$ is defined similarly on $|G|$.
This is equivalent to finding the smallest closed interval $I$ such that $(p, p')$ are in the same path-connected component in $f^{-1}(I)$.
Given a pair of continuous maps $\Phi : |F| \rightarrow |G|$ and $\Psi \colon |G| \rightarrow |F|$, we can define the set of matched pairs
\[C(\Phi, \Psi) = \{(p, \Phi(p)) : p \in |F|\} \cup \{(\Psi(q), q) : q \in |G|\}\] 
and distortion as
\[D (\Phi, \Psi) = \sup_{(p,q),(p',q')\in C(\Phi,\Psi)}\tfrac12|{d_f(p,p')-d_g(q,q')|}.\]
Then the functional distortion distance is defined as follows.
\begin{definition}[\cite{Bauer2013}]\label{def:fd}
For a pair of continuous maps $\Phi : |F| \rightarrow |G|$ and $\Psi \colon |G| \rightarrow |F|$, the functional distortion distance is 
\[d_{FD}(F,G) = \inf_{\Phi, \Psi}\max\bigl\{D(\Phi,\Psi), ||{f-g\circ\Phi}||_\infty,\ ||{g-f\circ\Psi}||_\infty\}.\]
\end{definition}
Hence, maps with small functional distortion change heights only slightly and approximately preserve distances between pairs of points. 
In this paper, we call $||{f-g\circ\Phi}||_\infty$ and $||{g-f\circ\Psi}||_\infty$ the \emph{height errors} and $D(\Phi, \Psi)$ the \emph{distortion term}. Setting $FD(\Phi, \Psi) = \max\bigl\{D(\Phi,\Psi), ||{f-g\circ\Phi}||_\infty,\ ||{g-f\circ\Psi}||_\infty\}$, we have that, for every pair $(\Phi, \Psi)$,
\[d_{FD}(F,G) \leq FD(\Phi, \Psi)  .\]

\begin{lemma}
\label{lem-hs}
Let $F$ be a mapper graph with a continuous function $f \colon |F| \to \mathbb{R}$.
\begin{enumerate}[(a)]
\item Let $P$ be a path component of $f^{-1}[\alpha,\beta]$, where $\alpha\le \beta \in \R$, with $A=\lceil\alpha/\delta\rceil$ and $B=\lfloor\beta/\delta\rfloor$. If $P$ contains no vertex, it lies inside one open edge. Otherwise, all vertices of $P$ form a component of $F_{[A, B]}$, and every point of $P$ inside an edge lies on an edge with an endpoint in $P$.
\item $d_f$ satisfies the triangle inequality.
\item If $p,q$ lie on a common closed edge then $d_f(p,q)=\abs{f(p)-f(q)}$.
\end{enumerate}
\end{lemma}

\begin{figure}[ht]
    \centering
    \includegraphics[width=0.85\textwidth]{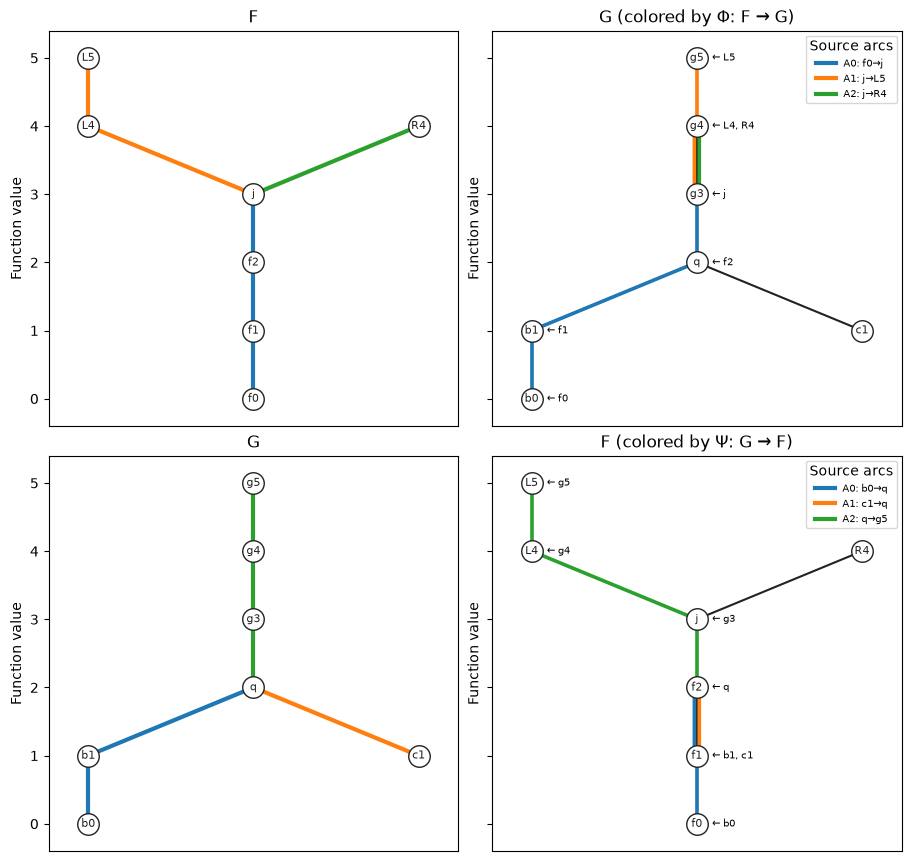}
    \caption{Metro-map visualization, colored by source arc, of FD maps from a $1$-interleaving between a Y-shaped graph $F$ and an inverted Y-shaped graph $G$. 
    Top: arcs of $F$ and their images under $\Phi$; e.g., orange $j$--$L4$--$L5$ maps to $g3$--$g4$--$g5$, green $j$--$R4$ runs parallel to it along $g3$--$g4$, and black $c1$--$q$ is not in the image.
    Bottom: same for $\Psi$.}
    \label{fig-metromap}
\end{figure}

We visualize the maps $\Phi$ and $\Psi$ using a metro-map drawing convention \cite{fink2013metro,wu2020survey}.
For each map, we draw the source and target graphs side by side on a common height axis, as illustrated in \cref{fig-metromap}.
We decompose the source graph into arcs, where an arc is a maximal path whose interior vertices have degree two.
Each arc is assigned a color, and its image in the target graph is drawn in the same color.
When the images of several arcs traverse the same target edge, they are drawn as parallel curves to distinguish them.
Target edges outside the image of the map are drawn in black, while source edges mapped to a single vertex are represented by small loops at that vertex.
The labels on the target vertices indicate their preimages among the source vertices.

\subsection{Mapper Realizations and Reeb Graphs}\label{ssec-realization}
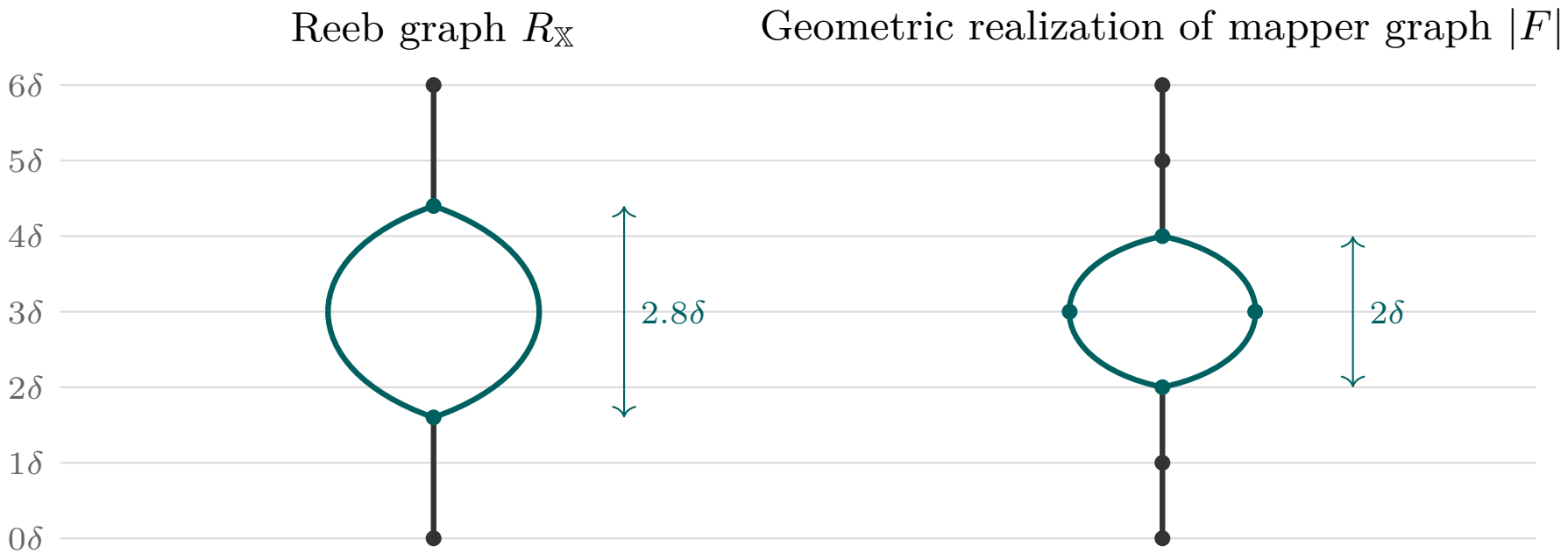
\begin{figure}[t]
\centering
{\color{black}
\begin{tikzpicture}[x=1.25cm,y=0.57cm,line cap=round,every node/.style={font=\small}]
  \foreach \i in {0,...,6}{
    \draw[black!14,thin] (-0.25,\i)--(8.65,\i);
    \node[left,font=\scriptsize,black!60] at (-0.25,\i) {$\i\delta$};
  }
  \node[above] at (2.0,6.25) {Reeb graph $R_\X$};
  \node[above] at (6.4,6.25) {Geometric realization of mapper graph $\abs F$};
  \draw[black!80,very thick] (2,0)--(2,1.6) (2,4.4)--(2,6);
  \draw[teal!75!black,very thick]
    (2,1.6) .. controls (1.15,2.25) and (1.15,3.75) .. (2,4.4)
    (2,1.6) .. controls (2.85,2.25) and (2.85,3.75) .. (2,4.4);
  \foreach \y in {0,6}{\fill[black!80] (2,\y) circle (1.7pt);}
  \foreach \y in {1.6,4.4}{\fill[teal!75!black] (2,\y) circle (1.7pt);}
  \draw[black!80,very thick] (6.4,0)--(6.4,2) (6.4,4)--(6.4,6);
  \draw[teal!75!black,very thick]
    (6.4,2) .. controls (5.65,2.35) and (5.65,3.65) .. (6.4,4)
    (6.4,2) .. controls (7.15,2.35) and (7.15,3.65) .. (6.4,4);
  \foreach \y in {0,1,5,6}{\fill[black!80] (6.4,\y) circle (1.7pt);}
  \foreach \y in {2,4}{\fill[teal!75!black] (6.4,\y) circle (1.7pt);}
  \fill[teal!75!black] (5.84,3) circle (1.7pt);
  \fill[teal!75!black] (6.96,3) circle (1.7pt);
  \draw[teal!75!black,<->,thin] (3.15,1.6)--node[right,font=\scriptsize]{$2.8\delta$}(3.15,4.4);
  \draw[teal!75!black,<->,thin] (7.55,2)--node[right,font=\scriptsize]{$2\delta$}(7.55,4);
\end{tikzpicture}
\caption{A Reeb graph $R_\X$ (left) and the realization $|F|$ of its mapper graph (right). The loop’s critical values lie between grid levels, so the two graphs differ.}\label{fig-reeb_mapper}
}
\end{figure}

Let $(\X,f)$ be a constructible $\R-$space with Reeb graph $R_\X$ (see \cite{deSilva2016}) and mapper graph $F$.
The functional distortion maps of \cref{sec-construction} are defined on realization $|F|$, which need not coincide with $R_\X$ (\cref{fig-reeb_mapper}).
We denote the Reeb interleaving distance as $d_R$ to distinguish it from $d_I$ of \cref{def:interleavingDistance}.
We have the following, proved in \cref{app-bkgd}.

\begin{lemma}\label{lem-realization}
For a mapper graph $F$, $(|F|,f)$ is a Reeb graph whose mapper graph is $F$.
\end{lemma}

\begin{proposition}\label{prop-relations}
Let $\X,\Y$ be constructible $\R$-spaces with mapper graphs $F,G$. Then 
\begin{enumerate}[(a)]
\item $d_R(R_\X,\abs F)\le\delta$, and hence $d_{FD}(R_\X,\abs F)\le3\delta$;
\item $\abs{d_R(\abs F,\abs G)-\delta d_I(F,G)}\leq\delta$
\item $(d_I(F,G)-1)\delta\leq d_R(\abs F,\abs G)\leq d_{FD}(F,G)$;
\item if $F$ and $G$ admit an $n$-interleaving, then $d_{FD}(R_\X,R_\Y)\le3(n+1)\delta$.
\end{enumerate}
\end{proposition}

\subsection{Bounds on Functional Distortion from Interleavings}
\label{ssec-bound}
We aim to construct explicit continuous maps with bounded functional distortion from an interleaving of mapper graphs.
For Reeb graphs, the interleaving and functional distortion distances satisfy $d_R \le d_{\mathrm{FD}} \le 3d_R$ \cite[Theorem 16]{Bauer2015}, with constants that are shown to be tight~\cite[Theorem~1.1]{bauer2025tight}.
In this work, we focus on the upper bound, since our goal is to construct
functional distortion maps with guaranteed quality.
In~\cite{Bauer2015}, the existence of these maps arises from Michael's selection theorem and is not explicit.
In~\cite[Theorem~3.9]{bauer2025tight}, the stronger bound $d_{\mathrm{FC}}\le 3d_R$ on the functional contortion distance, where $d_{\mathrm{FC}}\ge d_{\mathrm{FD}}$, is proved by fixing images of discrete points and extending along paths in connected sets, with arbitrarily small slack to compensate for issues where an infimum cannot be realized with a valid map. 
Our input, by contrast, is an $n$-interleaving of mapper graphs on a grid of resolution $\delta$.
We adapt the latter strategy to construct maps explicitly and bound their functional distortion by $3n\delta$ (\cref{thm-bound}).
The proof uses only the following properties of the admissible sets defined in \cref{ssec-interleaving_ilp}.

\begin{lemma}
\label{lem-evt}
Let $(\varphi,\psi)$ be an $n$-interleaving with $n\ge 1$.
For every edge $e=uv$ of $F$, we have $\cA_e\subseteq\cA_u\cap\cA_v$.
For every vertex $v$ of $F$ at height $t$ and every $y\in\cA_v$, we have $\cA_y\subseteq[v]_{[t-2n,t+2n]}$.
Both statements also hold with $(F,\varphi)$ and $(G,\psi)$ exchanged.
\end{lemma}
Naturality gives the first inclusion, and the interleaving triangle on vertices gives the second.

\subsection{Fr\'echet Distance}
\label{ssec-frechet}
In \cref{sec-construction}, each map sends an edge of one mapper graph along a path in the other.
To compute distortion later, we must also decide how quickly that path is traversed.
This choice determines the height errors $||{f-g\circ\Phi}||_\infty$ and $||{g-f\circ\Psi}||_\infty$, which are the differences between the height of each point on an edge and the height of its image along the path.
The \emph{Fr\'echet distance} measures the smallest possible error over such matchings.

\begin{definition}[\cite{alt1995computing}]
\label{def-frechet}
For continuous $\alpha\colon[0,1]\to\R$ and $\beta\colon[0,1]\to\R$, the \emph{Fr\'echet distance} is
\[
d_{Fr}(\alpha,\beta)
=
\inf_{\mu,\lambda}
\max_{u\in[0,1]}
\lvert\alpha(\mu(u))-\beta(\lambda(u))\rvert,
\]
where the infimum is over continuous nondecreasing surjections $\mu,\lambda\colon[0,1]\to[0,1]$.
\end{definition}

The reparameterizations traverse both functions without going back and may pause.
Requiring them to be strictly increasing does not change the infimum, but it may never be attained.
For curves with $p$ and $q$ segments, the Fr\'echet distance can be computed in $O(pq\log(pq))$ time~\cite{alt1995computing}.
In our case, the problem is one-dimensional, so it has more structure. For two monotone functions, $d_{Fr}$ is the largest difference at the two ends \cite{driemel2016clustering}, and it can be computed faster when one curve has far fewer vertices than the other \cite{blank2024faster}.
Our setting is an extreme case of this imbalance.
Here, $\alpha$ is the height along an edge, a single increasing segment, and $\beta$ is the height along the walk.
We give a closed formula and a linear-time algorithm for this particular case in \cref{thm-frechet}.

\section{Constructing a functional distortion map from interleavings} 
\label{sec-construction}

 Fix an $n$-interleaving $(\varphi, \psi)$ between $F$ and $G$. 
 When $n=0$, a $0$-interleaving map induces a height-preserving isomorphism between the mapper graphs $F$ and $G$ themselves. 
 This can be viewed as a pair of functional distortion maps with $FD(\Phi,\Psi)=0$.
 Hence, the construction of $(\Phi, \Psi)$ is immediate in this case.
For the rest of the construction, we assume $n \ge 1$.

\subsection{Data structures for representations}
\label{ssec-datastructure}

\subparagraph{Mapper graphs and points.}
We store a mapper graph $F$ as an adjacency list together with the height index of each vertex.
A point of $|F|$ represents either a vertex or a point denoted $e(h)$, where $e$ is an edge and $h \in \R$ is a height strictly between the heights of its endpoints. 
All heights are stored in $\Q$, so the functional distortion calculated in \cref{sec-compute_fd} is exact.

\subparagraph{Interleaving.}
The ILP in~\cite{cereeberus} returns an optimal upper bound $n$ on the interleaving distance and the corresponding maps $\varphi,\psi$ as block-diagonal $0/1$ matrices with one $1$ per column.
By Eq.~\eqref{eq:smoothing}, a vertex at height $i$ in $G^n$ represents a component of $G_{[i-n,i+n]}$, while an edge from $i$ to $i+1$ represents a component of $G_{[i-n+1,i+n]}$.
Graph searches on these slices recover the components, and hence the admissible sets $\cA_v,\cA_e\subseteq V(G)$ of \cref{ssec-interleaving_ilp}.

\subparagraph{Functional distortion maps.}
A \emph{functional distortion map} (FD map) $\Phi: \abs  F\to \abs G$ is stored as a vertex map $\Phi_V \colon V(F) \to V(G)$, along with a route in $G$ for each  $e \in E(F)$, as follows.

\begin{definition}
\label{def-route}
Let $e$ be an edge of $F$ from height index $i$ to $i+1$ so that $\abs {e}$ has heights in $[\delta i, \delta(i+1)]$. 
A \emph{route} for $e$ is a walk $R=(r_0,\dots,r_k)$ given by vertices in $G$ with  $k\ge0$. 
For $k \geq 1$, this walk is also given with a collection of  \emph{breakpoints} of $e$, $0=s_0<s_1<\dots<s_k=1$; when not specified we assume $s_j = \tfrac{j}{k}$. 
\end{definition}

This data defines the portion of the map $\Phi \colon  \abs e\to\abs G$ as follows. 
If $k=0$,  the map is constant on $|e|$ with value $r_0$; otherwise, the portion of $\abs e$ with height in $[\delta(i+s_i),\delta(i+s_{i+1})]$ is mapped linearly onto the edge $\abs{r_ir_{i+1}}$ in $G$ (unique, as mapper graphs here have no parallel edges). 
The portions of $\abs{e}$ with heights in each $[\delta(i+s_i),\delta(i+s_{i+1})]$ are called the \emph{pieces} of $e$.
To ensure that $\Phi$ is a continuous map, for each edge $e = uv \in E(F)$ we require that the route for $e$ satisfies $r_0=\Phi(u)$ and  $r_k=\Phi(v)$.
We define $\Psi\colon \abs G \to \abs F$ similarly.

\subsection{Algorithm}
\label{ssec-algorithm}

\begin{figure}[t]
\centering
\begin{tikzpicture}[scale=0.95, every node/.style={font=\small},
  vtx/.style={circle,fill=black,inner sep=1.3pt}]
  \node[vtx,label=left:{$u$ (height $t$)}] (u) at (0,0.4) {};
  \node[vtx,label=left:{$v$ (height $t{+}1$)}] (v) at (0,1.9) {};
  \draw[very thick] (u)--node[right]{$e$}(v);
  \node at (0,-0.5) {$F$};
  \draw[->,thick] (1.0,1.15)--node[above]{$\Phi$}(2.6,1.15);
  \begin{scope}[shift={(5.2,0)}]
    \draw[fill=blue!10,draw=blue!50] (0.2,0.5) ellipse (2.1 and 1.0);
    \draw[fill=orange!15,draw=orange!60,fill opacity=0.6] (1.6,1.6) ellipse (2.0 and 1.0);
    \node[blue!60!black] at (-1.2,-0.35) {$\cA_u$};
    \node[orange!60!black] at (3.3,2.35) {$\cA_v$};
    \node[vtx,label=left:{$\Phi(u)$}] (pu) at (-1.0,0.6) {};
    \node[vtx] (a) at (-0.2,1.0) {};
    \node[vtx] (b) at (0.5,0.5) {};
    \node[vtx,label=below right:{$w_e$}] (w) at (1.1,1.1) {};
    \node[vtx] (c) at (1.9,1.7) {};
    \node[vtx,label=right:{$\Phi(v)$}] (pv) at (2.7,1.5) {};
    \draw[very thick,blue!70!black] (pu)--(a)--(b)--(w);
    \draw[very thick,orange!80!black] (w)--(c)--(pv);
    \node[blue!70!black] at (0.3,0.15) {$P_1$};
    \node[orange!80!black] at (1.75,2.05) {$P_2$};
    \node at (0.75,1.45) {$\cA_e$};
    \node at (0.9,-0.9) {$G$};
  \end{scope}
\end{tikzpicture}
\caption{The route $R_e$ of an edge $e$: $P_1 \subseteq |\cA_u|$ followed by  $P_2 \subseteq |\cA_v|$, meeting at $w_e \in\cA_e$.}
\label{fig-route}
\end{figure}
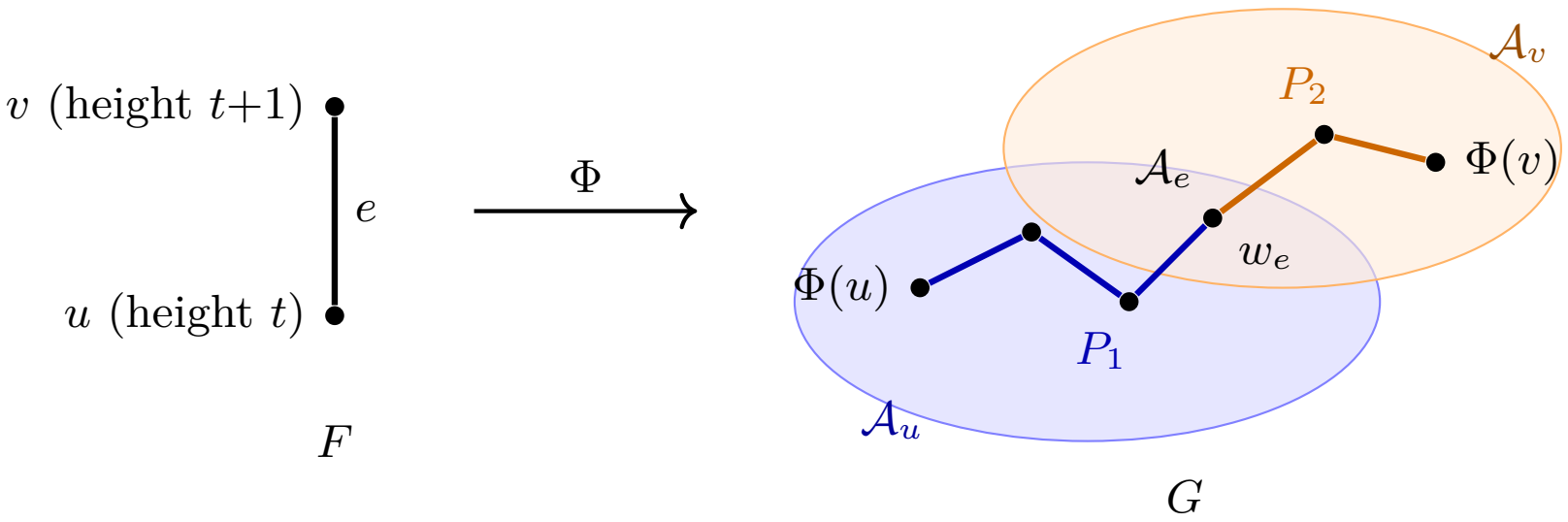

We now construct $\Phi$ from the admissible sets of \cref{ssec-interleaving_ilp} given an $n$-interleaving $(\phi,\psi)$, as described in \cref{alg-construct}.
Note that by setup from the mapper input, all edges have height $\delta$ and so adjacent vertex heights differ by $\delta$. 
First, for each vertex $v$ of $F$, fix a choice of vertex $\Phi(v)\in\cA_v$ from its admissible set. 
Next, consider an edge $e=uv$. 
By \cref{lem-evt}, 
$\cA_e \subseteq \cA_u \cap \cA_v$, so  we can choose a hand-off vertex $w_e\in\cA_e$ inspired by the construction of \cite{bauer2025tight}. 
Then, because the subgraphs induced on $\cA_u$ and $\cA_v$ are connected, 
we find a path $P_1$ from $\Phi(u)$ to $w_e$ inside $\cA_u$, and a path $P_2$ from $w_e$ to $\Phi(v)$ inside $\cA_v$.
Their concatenation is stored as the route $R_e$ of $e$ (\cref{fig-route}).
The map $\Psi \colon \abs{G} \to \abs{F}$ is constructed similarly. 

\begin{algorithm}[h]
\caption{FD map $\Phi\colon\abs{F}\to\abs{G}$ from an $n$-interleaving}
\label{alg-construct}
\begin{algorithmic}[1]
\Require admissible sets $\cA_v,\cA_e\subseteq V(G)$ of an $n$-interleaving, $n\ge1$
\For{each vertex $v$ of $F$}
  \State choose a vertex $\Phi(v)\in\cA_v$
  \Comment{e.g., one closest in height to $f(v)$}
\EndFor
\For{each edge $e=uv$ of $F$, with lower end $u$ and upper end $v$}
  \State choose a hand-off vertex $w_e\in\cA_e$
  \Comment{$\cA_e\subseteq\cA_u\cap\cA_v$ by \cref{lem-evt}}
  \State find a path $P_1$ from $\Phi(u)$ to $w_e$ in the subgraph induced on $\cA_u$
  \State find a path $P_2$ from $w_e$ to $\Phi(v)$ in the subgraph induced on $\cA_v$
  \State $R_e\gets P_1$ followed by $P_2$
  \State Choose breakpoints for $R_e$ 
  \Comment{Default is $s_i = \tfrac{i}{k}$; alternative is \cref{alg-frechet}}
\EndFor
\State \Return $\Phi$
\end{algorithmic}
\end{algorithm}

Each route starts at the chosen image of its lower endpoint and ends at the chosen image of its upper endpoint.
Hence the maps defined on edges agree at every vertex, and together define a continuous map $\Phi\colon\abs F\to\abs G$.
We have the following bound between maps on the geometric realizations that holds for every choice made in the construction.

\begin{theorem}
\label{thm-bound}
Let $(\varphi,\psi)$ be an $n$-interleaving with $n\ge1$.
For every choice of vertex images, hand-off vertices, paths, and breakpoints in \cref{alg-construct}, the resulting FD maps $\Phi,\Psi$ satisfy
\[
D(\Phi,\Psi)\le 3n\delta, \quad ||f-g\circ\Phi||_\infty \le (n+1)\delta, \quad ||g-f\circ\Psi||_\infty\le (n+1)\delta.
\]
In particular, $d_{FD}(F,G)\le FD(\Phi,\Psi)\le3n\delta$.
\end{theorem}
For $n=0$,  $FD(\Phi, \Psi) =0$, so the last bound also holds for $n=0$.
The proof (\cref{app-fd_bound}) has two parts and is similar in spirit to \cite[Theorem 3.9]{bauer2025tight}.
First, each point on an edge maps into the admissible set of at least one endpoint.
A vertex $x_p$ is an \emph{anchor} of $p\in\abs F$ if $p$ lies on a closed edge incident to $x$ and $\Phi(p)\in\abs{\cA_x}$, the realization of the subgraph induced on $\cA_x$. 
\cref{lem-anchor} gives existence of an anchor and bounds both height errors by $(n+1)\delta$.
For the distortion term, \cref{lem-evt} implies that $p$ and its round-trip image $\Psi(\Phi(p))$ lie in one component of the slice of radius $2n$ around the height of $x_p$; the analogous statement holds in $G$.
These round-trip connections let us transfer paths between  pairs in $C(\Phi,\Psi)$.
The proof of \cref{thm-bound} relies on showing that the resulting $d_f$ and $d_g$  differ by at most $6n\delta$, so $D(\Phi,\Psi)\le3n\delta$.
Since $(n+1)\delta\le 3n\delta$ for $n\ge1$, the three terms defining $FD(\Phi,\Psi)$ are at most $3n\delta$.

\subparagraph{Optimal reparameterization.}
\label{sec-reparameterization}

While \cref{thm-bound} shows that any choices made in the algorithm result in a pair of FD maps with distortion at most $3n\delta$, it is possible that the actual distortion of the constructed maps is lower. 
We choose the breakpoints of each fixed route to minimize its height error, although this need not decrease $D(\Phi,\Psi)$.
Let $e$ be an edge with endpoint height $t$ and $t+1$, so $f(\abs{e})=[t\delta,(t+1)\delta]$.
Let $h_0,\ldots,h_k$ be the heights of the successive vertices along its route $R_e$ with breakpoints $0=s_0<s_1<\cdots<s_k=1$.
Since both height functions are linear between consecutive times, the height error on $e$ is
\[
    \sup_{x \in \abs{e}} |f(x)-g(\Phi(x))|  = \max_{0\leq i\leq k}|h_i-(t+s_i)\delta|.
\]
Let $E_e$ denote the infimum of this error over all such reparameterizations.

\begin{theorem}
\label{thm-frechet}
The infimum $E_e$ is the Fr\'echet distance between the height curve of the route and the segment $[t\delta,(t+1)\delta]$ treated as paths in $\R$.
It is given by 
\[
    E_e=\max\left\{
        |h_0-t\delta|,
        |h_k-(t+1)\delta|,
        \max_i \operatorname{dist}(h_i,[t\delta,(t+1)\delta]),
        \frac12\max_{i\leq j}(h_i-h_j)
    \right\}.
\]
\end{theorem}

\begin{figure}[t]
    \centering
\begin{tikzpicture}[x=6.5cm,y=2.4cm, every node/.style={font=\small}]
  \draw[->] (0,0)--(1.15,0) node[right]{$s$};
  \draw[->] (0,0)--(0,1.2) node[above]{height};
  \draw (1,0.03)--(1,-0.03) node[below]{$1$};
  \draw (0.5,0.03)--(0.5,-0.03) node[below]{$\tfrac12$};
  \draw (0.02,1)--(-0.02,1) node[left]{$1$};
  \node[below left] at (0,0) {$0$};
  \draw[very thick] (0,0)--(1,1) node[right]{$\alpha_e$};
  \draw[very thick,blue!70!black] (0,0)--(0.47,1)--(0.53,0)--(1,1);
  \fill[blue!70!black] (0.47,1) circle (1.5pt) node[above left]{$r_1$};
  \fill[blue!70!black] (0.53,0) circle (1.5pt) node[below right]{$r_2$};
  \draw[<->,gray] (0.47,0.49)--node[left=-1pt,black,font=\scriptsize]{$d_e^*$}(0.47,0.97);
  \draw[<->,gray] (0.53,0.51)--node[right=-1pt,black,font=\scriptsize]{$d_e^*$}(0.53,0.03);
\end{tikzpicture}    
    \caption{
        An edge from height $0$ to $1$ (black) and a route with heights $0,1,0,1$ (blue) (here $\delta =1$).
        In the infimum, the drop from $r_1$ to $r_2$ gives $E_e=\frac12$, but attaining this error requires both vertices to be reached at $s=\frac12$.
        \cref{alg-frechet} perturbs these times slightly, the resulting error $d_e^*$ is at most $\frac{1}{2} + \eta$.
    }
    \label{fig-frechet}
\end{figure}
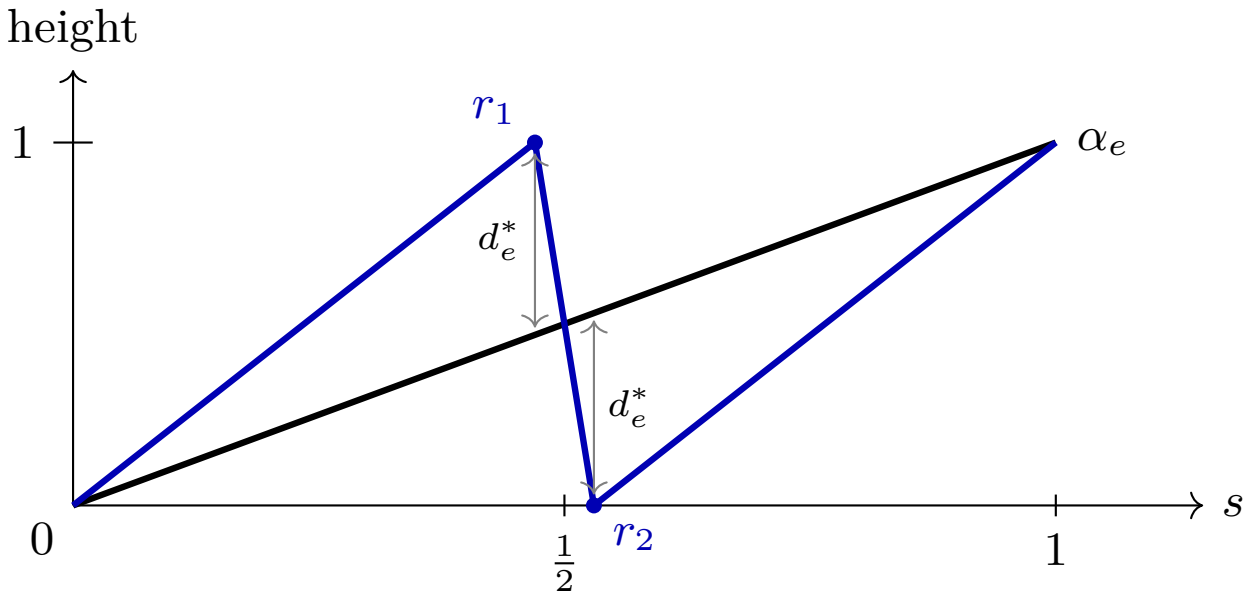

The proof is given in \cref{app-frechet}, which is a simplified version of the standard Fr\'echet distance algorithm.
The main idea is that by \cite[Observation 7.1]{bringmann2022tight}, $E_e$ is the maximum of the two endpoint errors, the route's maximum distance from $[t\delta,(t+1)\delta]$, and half its largest drop in height.
Because the route is piecewise linear, these quantities are attained at vertices.
Note that, as illustrated in \cref{fig-frechet}, the infimum $E_e$ may not be attained by a strictly increasing reparameterization.
For any $\eta>0$, a strictly increasing reparameterization with height error at most $E_e+\eta$ can be computed in $O(k)$ time as given in Algorithm~\ref{alg-frechet}, which computes $E_e$ and determines upper bounds $b_i$ on the times $s_i$.
Using these bounds, it constructs a non-decreasing sequence of times with height error at most $E_e$.
If necessary, a small perturbation makes the times strictly increase while adding at most $\eta$ to the height error.
\begin{algorithm}
\caption{Reparameterization of an edge to minimize Fr\'echet distance}
\label{alg-frechet}
\begin{algorithmic}[1]
\Require Lower height $t$, route heights $h_0,\dots,h_k$ with $k\ge1$, slack $\eta>0$
\Ensure $E_e$ and strictly increasing times $0=s_0<\cdots<s_k=1$
\State Compute $E_e$ using \cref{thm-frechet}
\State $b_k\gets 1$
\State \textbf{for} $i=k-1,\dots,0$: $b_i\gets\min\{b_{i+1},\ (h_i-t\delta+E_e)/\delta\}$
\State $s_0\gets 0$, $s_k\gets 1$
\State \textbf{for} $i=1,\dots,k-1$: $s_i\gets\min\{b_i,\ \max\{(h_i-t\delta)/\delta,\ s_{i-1}\}\}$
\State \textbf{if} $s_i=s_{i+1}$ for some $i$: $\lambda\gets\min\{1,\eta/\delta\}$; $s_i\gets(1-\lambda)s_i+\lambda\,i/k$ for all $i$
\State \Return $E_e,(s_1,\ldots,s_{k-1})$
\end{algorithmic}
\end{algorithm}

Since the edges can be reparameterized independently, \cref{alg-frechet} minimizes the global height error for the chosen routes up to slack $\eta$, giving (analogous statement holds for $\Psi$).
\[
    \max_e E_e \leq ||f-g\circ\Phi||_\infty \leq \max_e E_e+\eta.
\]

\subparagraph{Choices in the implementation.}
Although the $3n\delta$ guarantee holds for all choices in Algorithm~\ref{alg-construct}, the resulting functional distortion depends on these choices.
While our construction does not guarantee maps that minimize functional distortion, we use heuristics aimed at reducing it.
Our implementation restricts vertex images to vertices in $\cA_v$ closest in height to $f(v)$, and hand-off vertices to vertices in $\cA_e$ closest to height $(t+\frac12)\delta$.
The default rule favors routes with small height ranges and refines vertex choices by coordinate descent.
The default path selection minimizes the common height range of $P_1$ and $P_2$, breaking ties by the number of edges.
Ties are broken randomly using a fixed seed, and we set $\eta=10^{-3}$.

\section{Computing Functional Distortion}
\label{sec-compute_fd}
Let $\Phi: |F|\to |G|$ and $\Psi: |G|\to |F|$ be any pair of FD maps, not necessarily constructed from an interleaving.
Recall that cutting each edge at its breakpoints yields pieces.
For a piece of an edge $e$ of $F$, parameterized by $x(\sigma) (\sigma\in[0,1])$, we call the set $\{(x(\sigma),\Phi(x(\sigma))) : \sigma\in[0,1]\}\subseteq C(\Phi,\Psi)$ a \emph{segment} of $C(\Phi,\Psi)$.
Similarly, a piece of an edge of $G$ parameterized by $y(\sigma)$ defines the segment $\{(\Psi(y(\sigma)),y(\sigma)) : \sigma\in[0,1]\}\subseteq C(\Phi,\Psi)$.
The set $C(\Phi,\Psi)$ of \cref{ssec-func_dist} is the union of these segments.
Let $P$ denote the total number of segments.

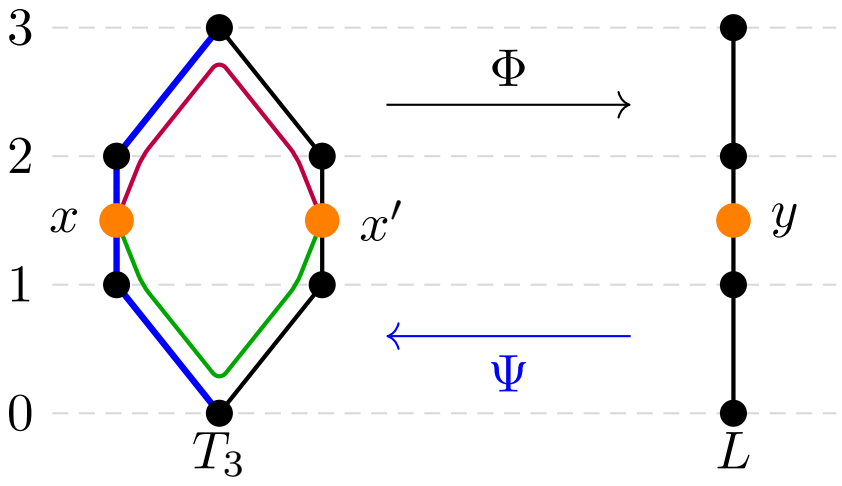
\begin{figure}[t]
    \centering
     \begin{tikzpicture}[scale=0.85,
        vertex/.style={circle,fill=black,inner sep=1.8pt},
        point/.style={circle,fill=orange,inner sep=2.3pt}]

        \foreach \h in {0,1,2,3}{
            \draw[gray!30,densely dashed] (-1.3,\h)--(4.8,\h);
            \node[left] at (-1.3,\h) {$\h$};
        }

        \draw[thick] (0,0)--(-0.8,1)--(-0.8,2)--(0,3)
            --(0.8,2)--(0.8,1)--cycle;
        \draw[blue,very thick] (0,0)--(-0.8,1)--(-0.8,2)--(0,3);

        \draw[purple,thick,rounded corners=2pt]
             (-0.8,1.5) --(-0.6,2)
            --(0,2.75)--(0.6,2)--(0.8,1.5);
        \draw[green!65!black,thick,rounded corners=2pt]
            (-0.8,1.5)--(-0.6,1)
            --(0,0.25)--(0.6,1)--(0.8,1.5);

        \foreach \p in {(0,0),(-0.8,1),(-0.8,2),
            (0,3),(0.8,2),(0.8,1)}
            \node[vertex] at \p {};

        \draw[thick] (4,0)--(4,3);
        \foreach \h in {0,1,2,3}
            \node[vertex] at (4,\h) {};

        \draw[->] (1.3,2.4)--node[above] {$\Phi$} (3.2,2.4);
        \draw[->,blue] (3.2,0.6)--node[below] {$\Psi$} (1.3,0.6);

        \node[point,label=left:$x$] at (-0.8,1.5) {};
        \node[point,label=right:$x'$] at (0.8,1.5) {};
        \node[point,label=right:$y$] at (4,1.5) {};

        \node[below] at (0,0) {$T_3$};
        \node[below] at (4,0) {$L$};
    \end{tikzpicture}
    \caption{
    $\Phi$ sends both arms of $T_3$ onto $L$, while $\Psi$ maps $L$ onto the blue arm, both preserving heights.
    The height errors are zero, and there are no breakpoints since edges map  onto single edges.
    Evaluating distortion only at vertices gives $1/2$.
    However, the two paths connecting $x$ and $x'$ (red and green) each have height range $3/2$, and since $\Phi(x)=\Phi(x')=y$, we obtain $D(\Phi,\Psi)=3/4$.
}
    \label{fig-breakpoint-example}
\end{figure}

Throughout this section, we rescale heights so that $\delta=1$.
Since $(f-g\circ\Phi)$ is affine on each piece of an edge in $F$, the height error $||f-g\circ\Phi||_\infty$ is attained at an endpoint of a piece (the same holds for $\Psi$).
Computing the distortion term $D(\Phi,\Psi)$ is more involved, as $d_f$ and $d_g$ are defined through paths and the supremum is taken over all pairs of points in $C(\Phi,\Psi)$.
Unlike the height errors, the distortion term cannot be computed by considering only vertices and breakpoints, as illustrated in \cref{fig-breakpoint-example}.
To reduce this to a finite computation, we first characterize the metric $d_f$ on pairs of edges.

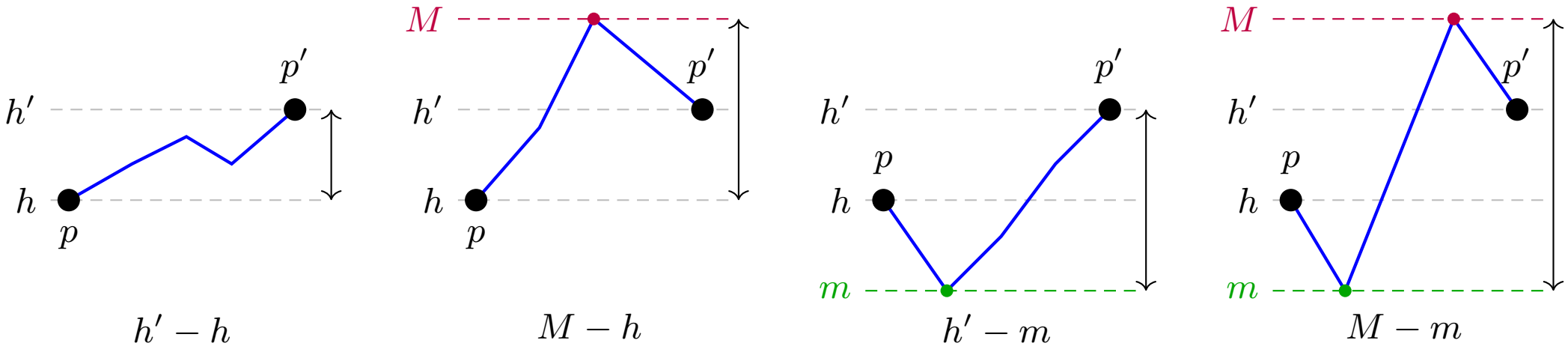
\begin{figure}[t]
    \centering
        \begin{tikzpicture}[
        scale=0.8,
        endpoint/.style={circle,fill=black,inner sep=2pt},
        guide/.style={gray!50,densely dashed},
        pathline/.style={blue,thick},
        every node/.style={font=\small}]

        \begin{scope}
            \draw[guide] (-0.2,1)--(2.8,1);
            \draw[guide] (-0.2,2)--(2.8,2);
            \node[left] at (-0.2,1) {$h$};
            \node[left] at (-0.2,2) {$h'$};

            \draw[pathline] (0,1)--(0.7,1.4)
                --(1.3,1.7)--(1.8,1.4)--(2.5,2);

            \node[endpoint,label=below:$p$] at (0,1) {};
            \node[endpoint,label=above:$p'$] at (2.5,2) {};

            \draw[<->] (2.9,1)--(2.9,2);
            \node[below] at (1.25,-0.1) {$h'-h$};
        \end{scope}

        \begin{scope}[xshift=4.5cm]
            \draw[guide] (-0.2,1)--(2.8,1);
            \draw[guide] (-0.2,2)--(2.8,2);
            \draw[purple,densely dashed] (-0.2,3)--(2.8,3);

            \node[left] at (-0.2,1) {$h$};
            \node[left] at (-0.2,2) {$h'$};
            \node[left,purple] at (-0.2,3) {$M$};

            \draw[pathline] (0,1)--(0.7,1.8)
                --(1.3,3)--(1.9,2.5)--(2.5,2);

            \node[endpoint,label=below:$p$] at (0,1) {};
            \node[endpoint,label=above:$p'$] at (2.5,2) {};
            \fill[purple] (1.3,3) circle (2pt);

            \draw[<->] (2.9,1)--(2.9,3);
            \node[below] at (1.25,-0.1) {$M-h$};
        \end{scope}

        \begin{scope}[xshift=9cm]
            \draw[guide] (-0.2,1)--(2.8,1);
            \draw[guide] (-0.2,2)--(2.8,2);
            \draw[green!65!black,densely dashed] (-0.2,0)--(2.8,0);

            \node[left] at (-0.2,1) {$h$};
            \node[left] at (-0.2,2) {$h'$};
            \node[left,green!65!black] at (-0.2,0) {$m$};

            \draw[pathline] (0,1)--(0.7,0)
                --(1.3,0.6)--(1.9,1.4)--(2.5,2);

            \node[endpoint,label=above:$p$] at (0,1) {};
            \node[endpoint,label=above:$p'$] at (2.5,2) {};
            \fill[green!65!black] (0.7,0) circle (2pt);

            \draw[<->] (2.9,0)--(2.9,2);
            \node[below] at (1.25,-0.1) {$h'-m$};
        \end{scope}

        \begin{scope}[xshift=13.5cm]
            \draw[guide] (-0.2,1)--(2.8,1);
            \draw[guide] (-0.2,2)--(2.8,2);
            \draw[purple,densely dashed] (-0.2,3)--(2.8,3);
            \draw[green!65!black,densely dashed] (-0.2,0)--(2.8,0);

            \node[left] at (-0.2,1) {$h$};
            \node[left] at (-0.2,2) {$h'$};
            \node[left,purple] at (-0.2,3) {$M$};
            \node[left,green!65!black] at (-0.2,0) {$m$};

            \draw[pathline] (0,1)--(0.6,0)
                --(1.2,1.5)--(1.8,3)--(2.5,2);

            \node[endpoint,label=above:$p$] at (0,1) {};
            \node[endpoint,label=above:$p'$] at (2.5,2) {};
            \fill[green!65!black] (0.6,0) circle (2pt);
            \fill[purple] (1.8,3) circle (2pt);

            \draw[<->] (2.9,0)--(2.9,3);
            \node[below] at (1.25,-0.1) {$M-m$};
        \end{scope}
    \end{tikzpicture}
    \caption{
        Four height ranges of a path from $p$ to $p'$ in $F$ ($h\leq h'$). 
        $M, m$ are integer vertex heights.
    }
    \label{fig-path-ranges}
\end{figure}

\subparagraph{Evaluating $d_f$ on a pair of edges.}
Let $e,e'$ be closed edges of $F$ with lower heights $t,t'$, respectively.
Recall that the distance $d_f$ between $p=e(h)$ and $p'=e'(h')$ is the minimum height range over all paths joining them.
This path will always exist, as the mappers are assumed to have one connected component. 
It suffices to consider simple paths, whose minimum and maximum heights occur either at their endpoints or vertices of $F$.
We define
\[
    \Delta(h,h')=d_f(e(h),e'(h')) \quad \text{on} \quad Q=[t,t+1]\times[t',t'+1].
\]
Assuming $h\leq h'$, the height range of such a path takes one of four forms (\cref{fig-path-ranges}).
Since vertex heights are integers, these give a piecewise-affine structure of $\Delta$, proved in \cref{app-edge-distance}.

\begin{theorem}
\label{thm-edge-distance}
The function $\Delta$ is affine on each triangle obtained by cutting $Q$ along
$\ell^+\colon h+h'=t+t'+1$ and, if $t=t'$, along $\ell^-\colon h=h'$.
Consequently, $\Delta$ is determined by its values at the four corners of $Q$, together with its value at the center when $t=t'$.
\end{theorem}

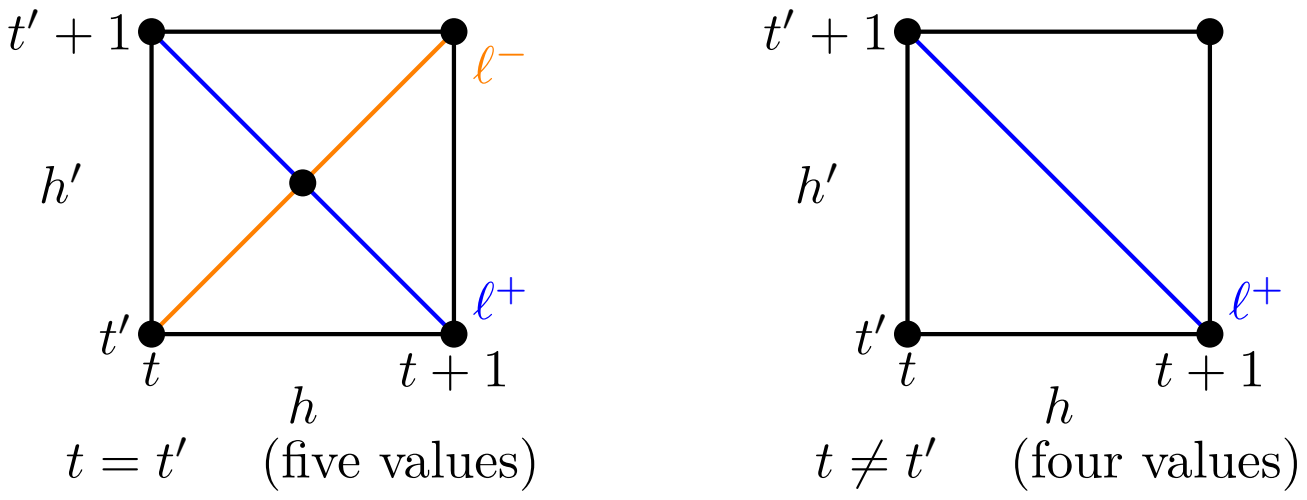
\begin{figure}[t]
    \centering
    \begin{tikzpicture}[
        x=2cm, y=2cm,
        sample/.style={circle,fill=black,inner sep=1.8pt}
    ]
        \foreach \panel in {0,1}{
            \begin{scope}[xshift=\panel*5cm]
                \draw[thick] (0,0) rectangle (1,1);
                \draw[blue,thick] (0,1)--(1,0);
                \node[blue,right] at (1,0.12) {$\ell^+$};

                \ifnum\panel=0
                    \draw[orange,thick] (0,0)--(1,1);
                    \node[orange,right] at (1,0.9) {$\ell^-$};
                    \node[sample] at (0.5,0.5) {};
                    \node at (0.5,-0.43) {$t=t'$ \quad (five values)};
                \else
                    \node at (0.5,-0.43) {$t\ne t'$ \quad (four values)};
                \fi

                \foreach \point in {(0,0),(0,1),(1,0),(1,1)}
                    \node[sample] at \point {};

                \node[below] at (0,0) {$t$};
                \node[below] at (1,0) {$t+1$};
                \node[below] at (0.5,-0.11) {$h$};
                \node[left] at (0,0) {$t'$};
                \node[left] at (0,1) {$t'+1$};
                \node[left] at (-0.16,0.5) {$h'$};
            \end{scope}
        }
    \end{tikzpicture}
    \caption{
        $\Delta$ is affine on each triangle of $Q$ and is determined by its values at the marked points.
    }
    \label{fig-edge-distance}
\end{figure}

As illustrated in \cref{fig-edge-distance}, the corners of $Q$ correspond to pairs of vertices, while its center corresponds to a pair of edge midpoints.
In our implementation, we instead evaluate $d_f$ directly using a precomputed connectivity table.
For vertices $x,x'$ of $F$ and a fixed integer lower height $a$, let $b(x,x';a)$ be the smallest upper height $b$ for which $x$ and $x'$ lie in the same connected component of $F[a,b]$, or $+\infty$ if none exists.
For each lower height $a$, we compute these values using a union--find sweep in increasing order of height.
For points $p=e(h)$ and $p'=e'(h')$ on distinct edges, we obtain
\[
    d_f(p,p')=
    \min_{\substack{x\in\partial e,\,
                    x'\in\partial e',\,a}}
    \left(
        \max\{b(x,x';a),h,h'\}
        -
        \min\{a,h,h'\}
    \right),
\]
where $a$ ranges over integer heights with
$a\leq\min\{f(x),f(x')\}$.
If $p$ and $p'$ lie on a common edge, then
$d_f(p,p')=|h-h'|$.
The computation for $d_g$ is done similarly.

\subparagraph{Computing $D(\Phi,\Psi)$.}
Let $A,B$ be two segments of $C(\Phi,\Psi)$ (possibly equal), parameterized by $A(\sigma)=(p_A(\sigma),q_A(\sigma))$ and $ B(\tau)=(p_B(\tau),q_B(\tau)),$
where $\sigma,\tau\in[0,1]$.
Here, $p_A(\sigma),p_B(\tau)\in |F|$ and $q_A(\sigma),q_B(\tau)\in |G|$.
We define the distance difference $\Lambda(\sigma,\tau)
    =d_f(p_A(\sigma),p_B(\tau))
    -d_g(q_A(\sigma),q_B(\tau))
$
so that
\[
    D(\Phi,\Psi)
    =\frac12\max_{A,B}
    \max_{(\sigma,\tau)\in[0,1]^2}
    |\Lambda(\sigma,\tau)|.
\]

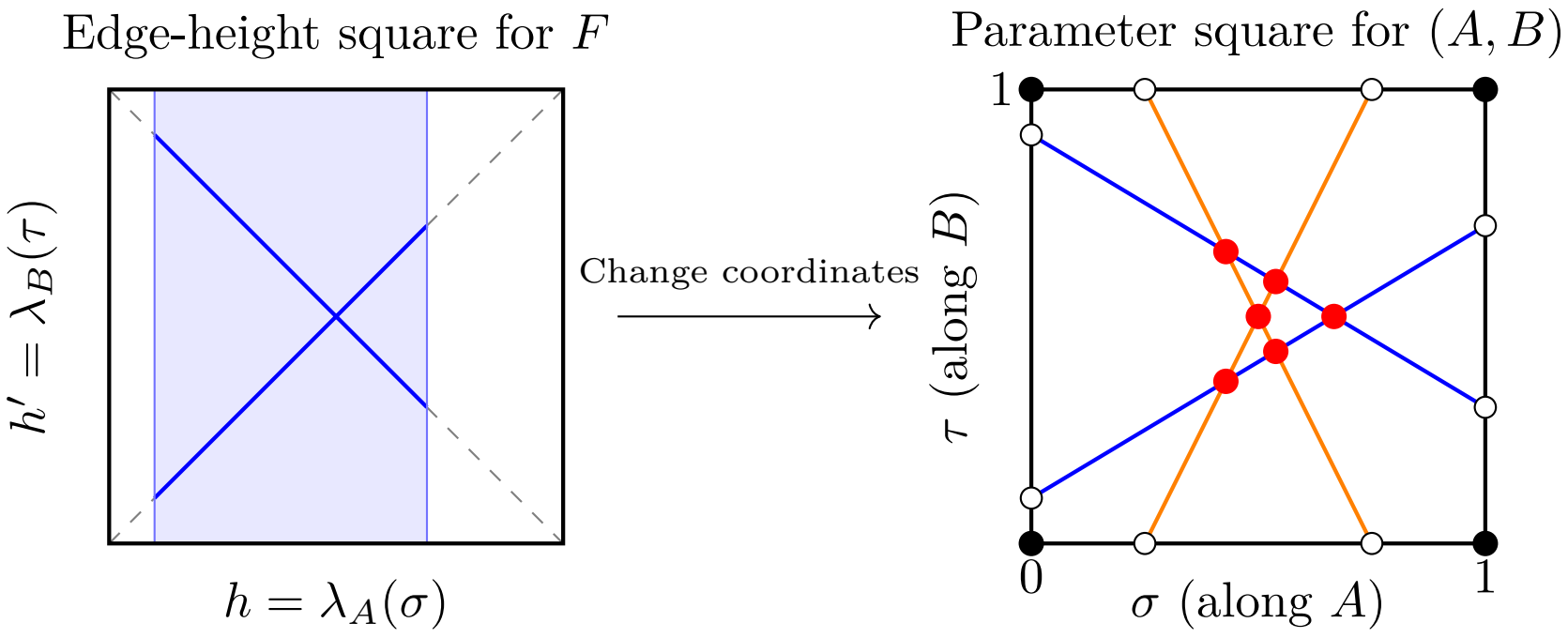
\begin{figure}[t]
    \centering
    \begin{tikzpicture}[
        x=3.2cm, y=3.2cm,
        corner/.style={circle,fill=black,inner sep=1.8pt},
        boundary/.style={circle,draw=black,fill=white,inner sep=1.5pt},
        crossing/.style={circle,fill=red,inner sep=1.8pt}
    ]
        \fill[blue!9] (0.1,0) rectangle (0.7,1);
        \draw[gray,dashed] (0,0)--(1,1) (0,1)--(1,0);
        \draw[blue,thick] (0.1,0.1)--(0.7,0.7)
                         (0.1,0.9)--(0.7,0.3);
        \draw[blue!55] (0.1,0) rectangle (0.7,1);
        \draw[thick] (0,0) rectangle (1,1);

        \node[above] at (0.5,1.03) {Edge-height square for $F$};
        \node[below] at (0.5,-0.04) {$h=\lambda_A(\sigma)$};
        \node[rotate=90] at (-0.17,0.5) {$h'=\lambda_B(\tau)$};

        \draw[->] (1.12,0.5)--(1.70,0.5)
            node[midway,above=2pt,font=\scriptsize] {Change coordinates};

        \begin{scope}[xshift=6.5cm]
            \draw[thick] (0,0) rectangle (1,1);
            \draw[blue,thick] (0,0.1)--(1,0.7)
                             (0,0.9)--(1,0.3);
            \draw[orange,thick] (0.25,0)--(0.75,1)
                               (0.25,1)--(0.75,0);

            \foreach \point in {(0,0),(0,1),(1,0),(1,1)}
                \node[corner] at \point {};

            \foreach \point in {
                (0,0.1),(1,0.7),(0,0.9),(1,0.3),
                (0.25,0),(0.75,1),(0.25,1),(0.75,0)
            }
                \node[boundary] at \point {};

            \node[crossing] at ({2/3},0.5) {};
            \node[crossing] at (0.5,0.5) {};
            \node[crossing] at ({3/7},{5/14}) {};
            \node[crossing] at ({3/7},{9/14}) {};
            \node[crossing] at ({7/13},{11/26}) {};
            \node[crossing] at ({7/13},{15/26}) {};

            \node[above] at (0.5,1.03) {Parameter square for $(A,B)$};
            \node[below] at (0.5,-0.04) {$\sigma$ (along $A$)};
            \node[rotate=90] at (-0.17,0.5) {$\tau$ (along $B$)};
            \node[below] at (0,0) {$0$};
            \node[below] at (1,0) {$1$};
            \node[left] at (0,1) {$1$};
        \end{scope}
    \end{tikzpicture}
    \caption{The diagonals in the shaded height rectangle become the blue switching lines for $d_f$ in parameter coordinates.
    Together with the orange lines for $d_g$, they give at most 18 marked candidates (corners and intersections), one of which maximizes $|\Lambda|$.}
    \label{fig-exact-distortion}
\end{figure}

Let $\lambda_A=f\circ p_A$ and $\lambda_B=f\circ p_B$ denote the heights of the first coordinates of the two segments.
Similarly, let $\mu_A=g\circ q_A$ and $\mu_B=g\circ q_B$ denote the heights of their second coordinates.
All four functions are affine in their respective parameters.
As $(\sigma,\tau)$ varies over $[0,1]^2$, the height pair $(\lambda_A(\sigma),\lambda_B(\tau))$ ranges over a product of two height intervals in the edge-height square for $F$.
The diagonals from \cref{thm-edge-distance} give the possible switching lines for $d_f$ when expressed in $(\sigma,\tau)$ coordinates (\cref{fig-exact-distortion}).
The switching lines for $d_g$ are obtained in the same way from $(\mu_A(\sigma),\mu_B(\tau))$.

\begin{theorem}
\label{thm-exact-distortion}
Let $\mathcal{L}(A,B)$ be the set of lines defined by
    $\lambda_A(\sigma)\pm\lambda_B(\tau)=k$, $\mu_A(\sigma)\pm\mu_B(\tau)=k$, and $k\in\mathbb{Z}$,
that intersect the interior of $[0,1]^2$.
Then $|\Lambda|$ attains its maximum at a corner of the square, an intersection of a line with its boundary, or an intersection of two nonparallel lines.
There are at most $18$ such candidate points.
\end{theorem}
The proof idea (\cref{app-line-box}) is to split the parameter square (\cref{fig-exact-distortion}) wherever either distance changes its affine formula.
On each resulting polygon, $\Lambda$ is affine, so $|\Lambda|$ attains its maximum at a polygon vertex.
These vertices are the original corners of the square and the points where switching lines meet the boundary or cross.
This gives at most $18$ points to check.

\cref{alg-exact-distortion} computes the functional distortion by evaluating the candidate points for every unordered pair of segments.
It also returns a witness, which is either a pair of points in $C(\Phi,\Psi)$ that attains the distortion term or a point that attains the maximum height error, depending on which term is larger.
This shows where the functional distortion is the worst.

\begin{algorithm}
\caption{Exact computation of $\operatorname{FD}(\Phi,\Psi)$}
\label{alg-exact-distortion}
\begin{algorithmic}[1]
\Require FD maps $\Phi,\Psi$
\State Compute the connectivity tables of $F$ and $G$
\State Construct the segments of $C(\Phi,\Psi)$
\State $\varepsilon_\Phi,\varepsilon_\Psi\gets$ maximum height errors at piece endpoints
\State $D\gets 0$
\For{each unordered pair of segments $(A,B)$, including $A=B$}
    \State Compute the candidate points using \cref{thm-exact-distortion}
    \State $D\gets\max\{D,\frac12\max|\Lambda|\}$ over the candidate points
\EndFor
\State \Return $\max\{D,\varepsilon_\Phi,\varepsilon_\Psi\}$ and a witness
\end{algorithmic}
\end{algorithm}

\subparagraph{Skipping pairs.}
\cref{alg-exact-distortion} examines all $\binom{P+1}{2}$ unordered segment pairs, which dominates its running time for large mapper graphs.
To avoid evaluating every pair, we take inspiration from the functional contortion distance~\cite{bauer2025tight}.
We upper bound the distortion of segment pairs using height and round-trip errors.
As the algorithm proceeds, it keeps track of the largest distortion found and skips any pair whose bound does not exceed the current maximum.
Because a skipped pair can never raise the maximum, pruning leaves the result exact.
\cref{app-skipping-pairs} gives the bounds and pruning algorithm.
\section{Complexity Analysis}
\label{sec-pipeline-complexity}

We analyze the computational cost of constructing FD maps from a given $n$-interleaving with $n\geq 1$ and evaluating their functional distortion.
Let $N_F$ and $N_G$ denote the total numbers of vertices and edges of $F$ and $G$, respectively, and let $N=N_F+N_G$.
Let $H$ be the maximum number of height levels in either graph.
Let $W_n(F)$ denote the largest number of vertices and edges of $F$ in any $2n+2$ consecutive height levels, define $W_n(G)$ analogously, and set $W=\max\{W_n(F),W_n(G)\}$.
Since each route consists of two simple paths of at most $W$ edges each, the number of segments $P$ of $C(\Phi,\Psi)$ satisfies $P\leq 2NW$.
\cref{tab-complexity} summarizes the computational cost of each step, with derivations in \cref{app-complexity}.

\begin{table}[ht]
\centering
\caption{Computational cost of the pipeline from a given $n$-interleaving.}
\label{tab-complexity}
\begin{tabular}{lc}
\hline
Step & Time complexity \\
\hline
Recovering admissible sets & $O(nN)$ \\
Map construction and reparameterization & $O(NW)$ \\
Precomputing distances & $O(HN^2)$ \\
Computing height errors & $O(P)$ \\
Computing distortion & $O(P^2)$ \\
\hline
\end{tabular}
\end{table}

\begin{proposition}
\label{prop-pipeline-complexity}
Given an $n$-interleaving, we can construct FD maps and evaluate their functional distortion in $O(nN+HN^2+N^2W^2)$ time.
\end{proposition}

\section{Experiments} 
\label{sec-experiments}

We test the functional distortion map construction and exact distortion computation on several pairs of mapper graphs. 
Given an $n$-interleaving from \cite{cereeberus}, we construct $(\Phi,\Psi)$ with \cref{alg-construct}, and evaluate $\FD(\Phi,\Psi)$ exactly.
The map construction and exact evaluation take well under a second for each tested pair (see \cref{app-experiment-timing} for detailed timings). 
Here, we highlight two examples with known functional distortion distances.
Code and additional examples are at \href{https://github.com/ishikaghosh2201/Mapper-Functional-Distortion}{https://github.com/ishikaghosh2201/Mapper-Functional-Distortion}.

\subparagraph*{Torus and line.}
\begin{figure}
  \centering
  \includegraphics[width=\linewidth]{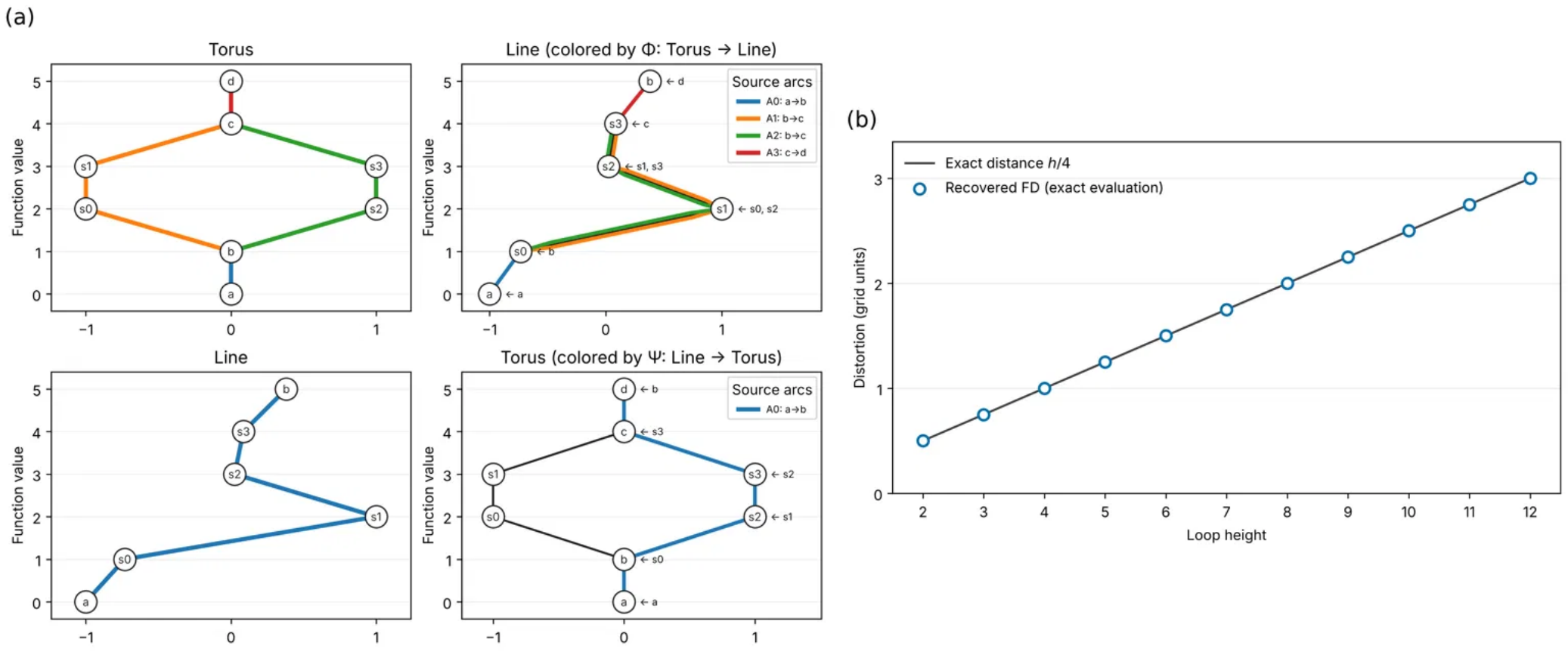}
  \caption{(a) Recovered maps for $h=3$, with $\Phi$ in the top row and $\Psi$ in the bottom row.
    (b) The computed $\FD(\Phi,\Psi)$ equals $d_{FD}(T_h,L)=h/4$ at all eleven tested heights.}
  \label{fig:torus-line}
\end{figure}
Let $L$ be the line mapper, with one vertex at each integer height.
Let $T_h$ be the mapper of an upright torus with height as the lens, which has a single loop of height $h$.
For every tested $h=2,\ldots,12$, the ILP returns $n=\lceil h/4\rceil$, and the recovered maps attain $\FD(\Phi,\Psi)=h/4$ (\cref{fig:torus-line}(b)).
Both maps preserve height, with $\Phi$ collapsing the loop onto $L$ and $\Psi$ choosing one arm (\cref{fig:torus-line}(a)).
As maps are height-preserving, only $\Phi$ collapsing the loop adds to $FD(\Phi, \Psi)$.
The two arm midpoints contribute to the maximum distortion, which are $h/2$ apart in $T_h$ but have the same image, giving $D(\Phi,\Psi)=h/4$.
We can see that these maps are optimal.
Let $b$ be the bottom of the loop. Any continuous map to $L$ identifies two points on opposite arms at heights $b+a$ and $b+h-a$ for some $a\in[0,h]$.
Every path between them passes through the bottom or the top of the loop, so they are at least $h/2$ apart in $T_h$, giving $d_{FD}(T_h,L)\ge h/4$.

\begin{figure}[!ht]
  \centering
  \includegraphics[width=\linewidth,height=.7\textheight,keepaspectratio]
    {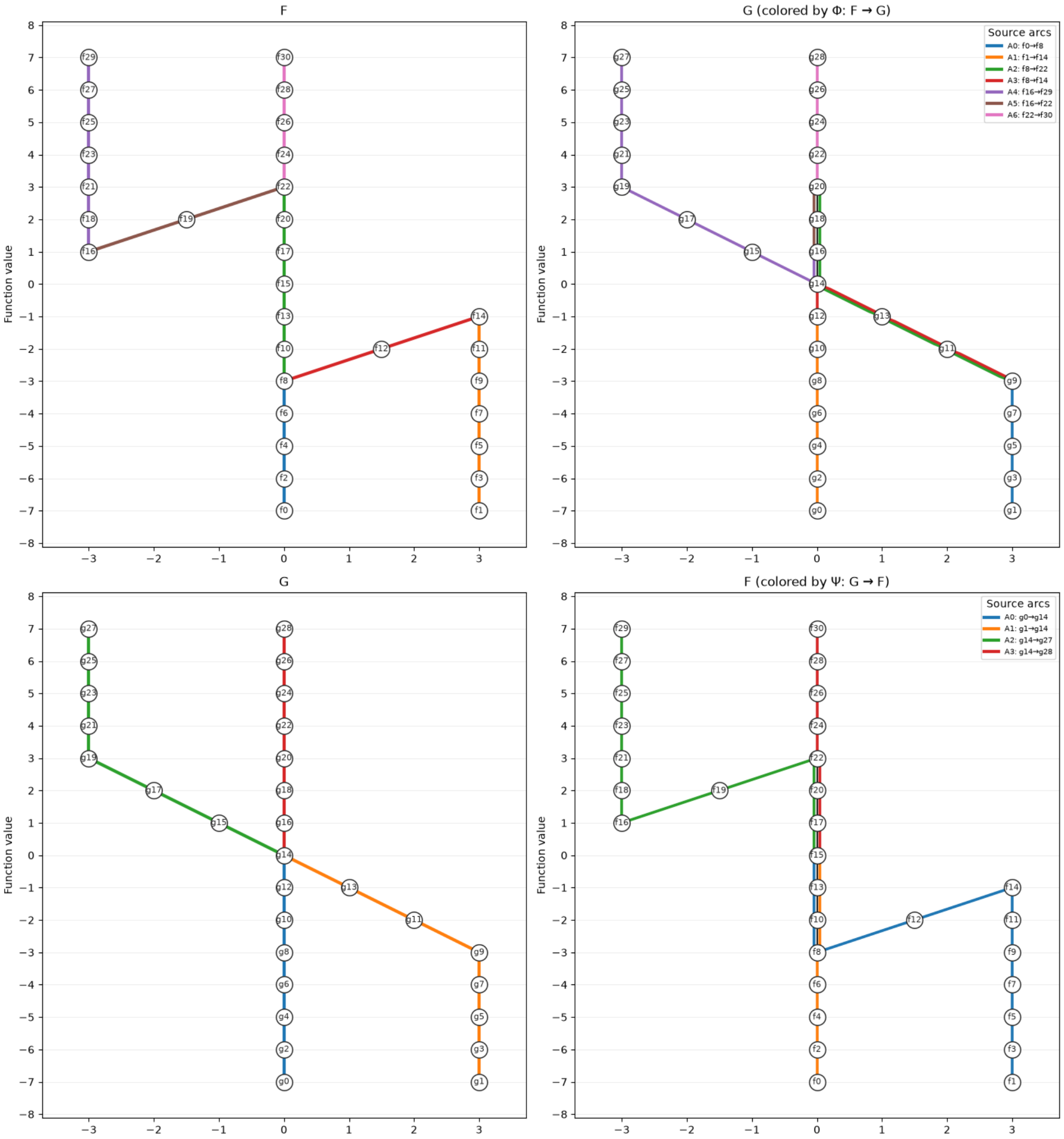}
  \caption{Recovered maps for the Reeb graphs that show the bound in \cite{bauer2025tight} is tight, with $\Phi\colon F\to G$ (top row) and $\Psi\colon G\to F$ (bottom row).
    Matching colors trace each source arc and its image.}
  \label{fig:exp-factor-three}
\end{figure}

\subparagraph*{Attaining the factor-three bound.}
We take the pair of Reeb graphs from \cite[Figure~5]{bauer2025tight} used to show the tight bound (\cref{fig:exp-factor-three}).
The resulting mapper graphs have grid interleaving distance $1$, and the constructed $(\Phi, \Psi)$ maps have $\FD(\Phi,\Psi)=3$, attaining the upper bound of \cref{thm-bound}.
Under $\Phi$, both branches of $F$ pass through the junction of $G$ at height $0$.
Any path in $F$ between the points mapping to this junction spans heights $-3$ to $3$, so their distance drops from $6$ to $0$, giving $D(\Phi,\Psi)=3$.

\section{Discussion}
\label{sec-discussion}

In this paper, we show that an $n$-interleaving of mapper graphs can be turned into a pair of FD maps whose functional distortion is at most $3n\delta$, and that the functional distortion of any pair of FD maps can be computed exactly.
To our knowledge, this is the first implementation that produces explicit continuous maps between mapper graphs with a bound on the functional distortion distance.
We emphasize that our method does not compute $d_{\mathrm{FD}}$: the output is an upper bound that depends on the interleaving returned by the ILP of~\cite{chambers2025towards} and on the choices made in \cref{alg-construct}.
Nevertheless, in small examples, the computed bound matches the known distances.
If the interleaving is optimal (that is $n = d_I$), then \cref{prop-relations}(c) gives $\mathrm{FD}(\Phi,\Psi) \le 3 d_I \delta \le 3 d_{\mathrm{FD}}(F,G) + 3\delta$.

This work is a first step, and several questions remain.
The resulting maps depend on the input graphs: when slices of the target graph have many components, many valid FD maps exist, and their distortions may differ.
We currently make the choices in the construction with simple heuristics aimed at keeping the distortion small, and an explicit optimization step, possibly guided by the witnesses, could tighten the bound further.
Moreover, a small functional distortion does not guarantee that the maps are intuitive.
The distortion constrains only heights and path lengths, so a route may travel horizontally, moving down and back up between branches of the target graph, which makes the maps hard to interpret visually even when the bound is good.
Finding maps that have low distortion and are also easy for domain scientists to interpret is an interesting direction.
On the computational side, the distortion evaluation dominates the running time and is the clearest target for speedups. 
On the practical side, explicit maps localize where two mapper graphs differ, which could help explain the effect of parameter choices or assess the stability of features under resampling.
Since the evaluation applies to any pair of FD maps, it can also be used to compare maps produced by other constructions.
We leave such applications, along with experiments on benchmark datasets and extensions beyond uniform covers, to future work.

\bibliography{references}
\clearpage
\appendix
\section{Proofs for \cref{sec:Bkgd}}
\label[appendix]{app-bkgd}

\begin{proof}[Proof of \cref{lem-hs}]
(a)
Since the vertex heights are integer multiples of $\delta$, a vertex belongs to $f^{-1}[\alpha,\beta]$ if and only if its height lies in $[A,B]$.
By monotonicity of $f$ along each edge, an edge is entirely contained in $f^{-1}[\alpha,\beta]$ if and only if both its endpoints lie in $F_{[A,B]}$.
Every other edge intersects $f^{-1}[\alpha,\beta]$ in either the empty set or a segment containing at most one endpoint.
Such segments cannot connect distinct components of $F_{[A,B]}$, and those containing no endpoint form individual path components.
The claim follows.

(b)
Let $\gamma$ be a path from $p$ to $p'$ and $\gamma'$ a path from $p'$ to $p''$.
Their height ranges are intervals that both contain $f(p')$, so the height of their concatenation is at most the sum of their heights.
Taking the infimum over both sides gives
\[
d_f(p,p'') \leq d_f(p,p') + d_f(p',p'').
\]

(c)
Every path from $p$ to $q$ has height at least $|f(p)-f(q)|$, and the segment of the edge between $p$ and $q$ attains this bound.
Hence $d_f(p,q)=|f(p)-f(q)|$.
\end{proof}

Combining (b) and (c), for points $p,q$ on a common closed edge and any $p'\in |F|$, we have
\[
|d_f(p,p')-d_f(q,p')|
\leq d_f(p,q)
=|f(p)-f(q)|.
\]
In particular, $d_f$ is continuous on $|F|\times |F|$.

\begin{proof}[Proof of \cref{lem-realization}]
Since $F$ is finite and $f$ is strictly monotone along each edge, $(|F|,f)$ is a constructible $\R$-space with finite level sets.
Thus every path component of a level set is a single point, and the Reeb graph of $(|F|,f)$ is $(|F|,f)$ itself.

The path components of $f^{-1}(U_{\sigma_i})$ each consist of a vertex of height $i$ together with the portions of its incident edges lying in the preimage.
The path components of $f^{-1}(U_{\tau_i})$ are precisely the open edges between heights $i$ and $i+1$.
The inclusion-induced maps recover the incidence relations between these vertices and edges.
Hence the mapper graph of $(|F|,f)$ is isomorphic to $F$.
\end{proof}

\begin{proof}[Proof of \cref{prop-relations}]
(a)
By \cref{lem-realization}, the mapper graphs of $\X$ and $|F|$ are isomorphic, so their mapper interleaving distance is zero, $d_I(F, |F|) = 0$.
Applying \cite[Proposition~5.3]{chambers2023bounding} gives
\[
d_R(R_\X,|F|)\leq\delta.
\]
The inequality $d_{FD}\leq 3d_R$ of \cite{Bauer2015} then gives
\[
d_{FD}(R_\X,|F|)\leq 3\delta.
\]

(b)
By \cref{lem-realization}, the mapper graphs of $|F|$ and $|G|$ are $F$ and $G$, respectively.
Thus \cite[Proposition~5.3]{chambers2023bounding} gives
\[
d_R(|F|,|G|)\leq (d_I+1)\delta.
\]

For the lower bound, let $\varepsilon$ be the size of an interleaving between the Reeb cosheaves of $|F|$ and $|G|$.
Let $n=\lceil\varepsilon/\delta\rceil$ be the smallest integer such that $n\delta\geq\varepsilon$.
Let $S\in\Open(\cU)$ be an open set in the Alexandrov topology on the cover $\cU$.
For every interval component $I$ of $|S|$, we have $I^\varepsilon\subseteq I^{n\delta}\subseteq |S^n|$.
Composing the Reeb interleaving maps with the maps induced by these inclusions gives an $n$-interleaving of $F$ and $G$.
Therefore,
\[
d_I\leq n=\left\lceil\frac{\varepsilon}{\delta}\right\rceil
\implies (d_I-1)\delta\leq\varepsilon.
\]
Taking the infimum over $\varepsilon$ gives $(d_I-1)\delta\leq d_R(|F|,|G|)$.
Combining the two bounds gives $\abs{d_R(|F|,|G|)-\delta d_I}\leq\delta$.

(c)
Combining (b) with the inequality $d_R\leq d_{FD}$ of \cite{Bauer2015} gives
\[
(d_I-1)\delta
\leq d_R(|F|,|G|)
\leq d_{FD}(F,G).
\]

(d)
Since $F$ and $G$ admit an $n$-interleaving, we have $d_I(F,G)\leq n$.
Applying \cite[Proposition~5.3]{chambers2023bounding} and the inequality $d_{FD}\leq 3d_R$ gives
\[
d_{FD}(R_\X,R_\Y)
\leq 3d_R(R_\X,R_\Y)
\leq 3(n+1)\delta.
\]
\end{proof}

\begin{proof}[Proof of \cref{lem-evt}]
Let $e=uv$ be an edge of $F$ with endpoints at heights $t$ and $t+1$, respectively.
By naturality of $\varphi$ with respect to the inclusions $S_{\tau_t}\subseteq S_{\sigma_t}$ and $S_{\tau_t}\subseteq S_{\sigma_{t+1}}$, the admissible set $\cA_e$ is contained in both $\cA_u$ and $\cA_v$.
Hence $\cA_e\subseteq\cA_u\cap\cA_v$.

Now let $v$ be a vertex of height $t$ and let $y\in\cA_v$ have height $s$.
Since $s\in[t-n,t+n]$, we have $S_{\sigma_s}\subseteq S_{\sigma_t}^n$.
The map induced by this inclusion sends $y$ to the component $\varphi_{S_{\sigma_t}}(v)$ represented by $\cA_v$.
By naturality of $\psi$, the component
$\psi_{S_{\sigma_t}^n}(\varphi_{S_{\sigma_t}}(v))$
contains $\cA_y$.
By the interleaving triangle, this component is
\[
F[S_{\sigma_t}\subseteq S_{\sigma_t}^{2n}](v)
=[v]_{[t-2n,t+2n]}.
\]
Therefore $\cA_y\subseteq[v]_{[t-2n,t+2n]}$.
The statements with $F$ and $G$ exchanged follow symmetrically.
\end{proof}
\section{Proof of \cref{thm-bound}}
\label[appendix]{app-fd_bound}

Let $\Phi$ and $\Psi$ be the maps produced by \cref{alg-construct},
and assume $n\ge1$.

\begin{lemma}
\label{lem-anchor}
Every $p\in\abs F$ has an anchor $x_p$ such that
\[
|f(p)-f(x_p)|\le \delta
\qquad\text{and}\qquad
|g(\Phi(p))-f(x_p)|\le n\delta.
\]
Consequently, $|f(p)-g(\Phi(p))|\le (n+1)\delta$.
\end{lemma}

\begin{proof}
A vertex is its own anchor.
If $p$ lies on an edge $e=uv$, then $\Phi(p)$ lies on an edge of $P_1$ or $P_2$.
That edge lies in $\abs{\cA_u}$ or $\abs{\cA_v}$, respectively, so the corresponding endpoint $x\in\{u,v\}$ is an anchor of $p$.
Let $i$ be the height index of $x$, so $f(x)=i\delta$.
Since $x$ is an endpoint of $e$, we have $|f(p)-f(x)|\le \delta$.
Also, $\cA_x$ is the vertex set of a component of $G_{[i-n,i+n]}$, so every point of $\abs{\cA_x}$ has height within $n\delta$ of $f(x)$.
The final inequality follows by the triangle inequality.
\end{proof}

For $p\in|F|$, write $x=x_p$ for its anchor and
let $t$ be the height of $x$, so $f(x)=t\delta$.
Let $\gamma_p$ be the path from $x$ to $p$ along their shared edge;
it has values in $[(t-1)\delta,(t+1)\delta]$,
and $\Phi(p)\in\abs{\cA_x}$, whose values lie in
$[(t-n)\delta,(t+n)\delta]$ by \cref{lem-anchor}.
We use $y_q$ for the anchor of $q\in|G|$,
and $\gamma_q$ for the path from $y_q$ to $q$ along their shared edge.

\begin{lemma}
\label{lem-extend}
Let $a\le b$ be integers and let $C$ be a component of $F_{[a,b]}$.
The sets $\cA_v$ for vertices $v\in C$ lie in one component of
$G_{[a-n,b+n]}$, denoted $\bar{\cA}(C)$.
If $[a,b]\subseteq[a',b']$ and $C$ is contained in a component $C'$
of $F_{[a',b']}$, then $\bar{\cA}(C)\subseteq\bar{\cA}(C')$.
The same holds with $F$ and $G$ exchanged.
\end{lemma}

\begin{proof}
Each $\cA_v$ is connected and lies in $G_{[a-n,b+n]}$.
If $u$ and $v$ are joined by an edge $e$ of $C$, then
$\emptyset\ne\cA_e\subseteq\cA_u\cap\cA_v$ by \cref{lem-evt}.
Since $C$ is connected, all the sets $\cA_v$ lie in a single
component $\bar{\cA}(C)$.
For the inclusion, $\bar{\cA}(C)$ is a connected subgraph of
$G_{[a'-n,b'+n]}$ and meets $\bar{\cA}(C')$ in $\cA_v$ for any
vertex $v\in C$.
\end{proof}

\begin{lemma}
\label{lem-common}
Let $c\le d$ be integers, let $Z$ be a component of $G_{[c,d]}$,
and set $Z'=\bar{\cA}(Z)$.
The path component of $f^{-1}[(c-n)\delta,(d+n)\delta]$
containing $\abs{Z'}$ contains
\begin{enumerate}
\item[(a)] every $p\in|F|$ with $\cA_x\subseteq Z$ and
$[t-n,t+n]\subseteq[c,d]$;
\item[(b)] every $\Psi(q)$ with $y_q\in Z$.
\end{enumerate}
In particular, any two points covered by (a) or (b) are at
$d_f$-distance at most $(d-c+2n)\delta$.
\end{lemma}

\begin{proof}
For (a), take a vertex $y\in\cA_x$.
Since $y\in Z$, \cref{lem-extend} gives $\cA_y\subseteq Z'$.
By \cref{lem-evt}, $\cA_y$ also lies in the component of
$F_{[t-2n,t+2n]}$ containing $x$.
Since $[t-2n,t+2n]\subseteq[c-n,d+n]$, this component meets $Z'$
in $\cA_y$ and is therefore contained in $Z'$.
In particular, $x\in Z'$.
The path $\gamma_p$ has values in
$[(t-1)\delta,(t+1)\delta]\subseteq[(c-n)\delta,(d+n)\delta]$,
because $[t-1,t+1]\subseteq[t-n,t+n]\subseteq[c,d]$.

For (b), \cref{lem-extend} gives $\cA_{y_q}\subseteq Z'$, so
$\Psi(q)\in\abs{\cA_{y_q}}\subseteq\abs{Z'}$.
The distance bound follows since $[(c-n)\delta,(d+n)\delta]$
has width $(d-c+2n)\delta$.
\end{proof}

\begin{proof}[Proof of \cref{thm-bound}]
We show that for $p,p'\in|F|$ and $q\in|G|$,
\begin{align}
d_g(\Phi(p),\Phi(p'))&\le d_f(p,p')+(2n+2)\delta, \label{eq-same_im}\\
d_f(p,p')&\le d_g(\Phi(p),\Phi(p'))+6n\delta, \label{eq-same_dom}\\
d_f(p,\Psi(q))&\le d_g(\Phi(p),q)+6n\delta. \label{eq-mixed}
\end{align}
The same arguments apply with $F$ and $G$ exchanged.
For each estimate, take an arbitrary interval $[\alpha,\beta]$
whose preimage contains a path joining the two points on the
right-hand side.

For \eqref{eq-same_im}, extend the path from $p$ to $p'$ to their
anchors $x$ and $x'$ by $\gamma_p$ and $\gamma_{p'}$.
Each of $\gamma_p$ and $\gamma_{p'}$ spans at most $\delta$ in value,
so the extended path lies in $f^{-1}[\alpha-\delta,\beta+\delta]$.
By \cref{lem-hs}(a), the anchors lie in one component $C$ of
$F_{[a,b]}$, where $a=\lceil\alpha/\delta\rceil-1$ and
$b=\lfloor\beta/\delta\rfloor+1$.
By \cref{lem-extend}, $\Phi(p)$ and $\Phi(p')$ lie in
$\abs{\bar{\cA}(C)}$, a path-connected set with values in
$[(a-n)\delta,(b+n)\delta]\subseteq
[\alpha-(n+1)\delta,\beta+(n+1)\delta]$.
Taking the infimum over $[\alpha,\beta]$ gives \eqref{eq-same_im}.

For \eqref{eq-same_dom} and \eqref{eq-mixed}, set
\[
I=[\alpha-2n\delta,\beta+2n\delta],\qquad
c=\lceil\alpha/\delta\rceil-2n,\qquad
d=\lfloor\beta/\delta\rfloor+2n.
\]
Since $g(\Phi(p))\in[\alpha,\beta]$ and
$\abs{t\delta-g(\Phi(p))}\le n\delta$, we have
$[(t-n)\delta,(t+n)\delta]\subseteq I$.
Since $t-n$ and $t+n$ are integers, this gives $[t-n,t+n]\subseteq[c,d]$.
Thus $\cA_x$ lies in $G_{[c,d]}$.
Extend the path at $\Phi(p)$ to a vertex of $\cA_x$ within
$\abs{\cA_x}$.

For \eqref{eq-same_dom}, extend the path at $\Phi(p')$ to a
vertex of $\cA_{x'}$ in the same way.
Its height band is also contained in $[c,d]$.
For \eqref{eq-mixed}, extend the path from $q$ to its anchor $y_q$
by $\gamma_q$.
The path $\gamma_q$ stays in $g^{-1}(I)$ because it spans at most
$\delta$ in value.
In either case, the extended path lies in $g^{-1}(I)$.

By \cref{lem-hs}(a), the two vertices reached by these extensions
lie in one component $Z$ of $G_{[c,d]}$.
Since $\cA_x$ is connected and meets $Z$, it lies in $Z$.
For \eqref{eq-same_dom}, the same holds for $\cA_{x'}$,
so \cref{lem-common}(a) bounds $d_f(p,p')$ by $(d-c+2n)\delta$.
For \eqref{eq-mixed}, we have $y_q\in Z$,
so \cref{lem-common}(a) and (b) bound $d_f(p,\Psi(q))$
by the same quantity.
Since $(d-c+2n)\delta\le\beta-\alpha+6n\delta$,
taking the infimum gives both estimates.

For any two pairs $(u,v),(u',v')\in C(\Phi,\Psi)$,
\eqref{eq-same_im}--\eqref{eq-mixed} and their exchanged versions
give $\abs{d_f(u,u')-d_g(v,v')}\le6n\delta$,
since $(2n+2)\delta\le6n\delta$.
It follows that $D(\Phi,\Psi)\le3n\delta$.
By \cref{lem-anchor}, both height errors are at most
$(n+1)\delta\le3n\delta$.
Therefore
\[
FD(\Phi,\Psi)
=\max\bigl\{D(\Phi,\Psi),\ ||f-g\circ\Phi||_\infty,\
                         ||g-f\circ\Psi||_\infty\bigr\}
\le3n\delta. \qedhere
\]
\end{proof}
\section{Proof of \cref{thm-frechet}}
\label[appendix]{app-frechet}

Let $E$ be the value given by the maximum in \cref{thm-frechet}.
By \cite[Observation~7.1]{bringmann2022tight}, $E$ is the Fr\'echet distance between the route's height curve and the directed segment from $t\delta$ to $(t+1)\delta$.
Every strictly increasing reparameterization gives a Fr\'echet matching, so its height error is at least $E$.

We now show that Algorithm~\ref{alg-frechet} constructs a strictly increasing reparameterization with height error at most $E+\eta$ for any $\eta>0$.
Write $a_i=h_i/\delta-t$ for the time at which the source height equals $h_i$, and set $r=E/\delta$.
Reaching route vertex $i$ at time $s_i$ gives height error $\delta|s_i-a_i|$, so the error at that vertex is at most $E$ precisely when $a_i-r\le s_i\le a_i+r$.

We first work backward through the route to compute upper bounds on the traversal times.
Since the times must be nondecreasing, the time at vertex $i$ cannot exceed the upper bound at any later vertex.
Starting from $b_k=1$, we therefore set
\[
b_i=\min\{a_i+r,b_{i+1}\}
    =\min\left\{1,\min_{i\le j<k}(a_j+r)\right\},
\qquad i=k-1,\ldots,0.
\]
The interval-distance term in $E$ gives $a_j+r\ge 0$ and $a_i-r\le 1$.
The largest-drop term gives $a_i-r\le a_j+r$ for every $j\ge i$.
Thus $b_i\ge 0$ and $a_i-r\le b_i$ for each $i<k$.

We then work forward from $s_0=0$, choosing the time closest to $a_i$ in $[s_{i-1},b_i]$ at each interior vertex:
\[
s_i=\min\{b_i,\max\{a_i,s_{i-1}\}\},
\qquad i=1,\ldots,k-1.
\]
The interval is nonempty because $s_{i-1}\le b_{i-1}\le b_i$.
Since $b_i\ge a_i-r$ and $b_i\le a_i+r$, this choice satisfies $a_i-r\le s_i\le a_i+r$.
Setting $s_k=1$ preserves the order because every $b_i\le 1$.
The endpoint terms in $E$ bound the errors at $s_0$ and $s_k$, so all vertex errors are at most $E$.

If two consecutive times coincide, set $\lambda=\min\{1,\eta/\delta\}$ and replace each $s_i$ by
\[
\widetilde{s}_i=(1-\lambda)s_i+\lambda i/k.
\]
The new times are strictly increasing and preserve the endpoints.
Each time changes by at most $\lambda$, so each vertex error increases by at most $\delta\lambda\le\eta$.
With strictly increasing times, the signed height difference is affine between consecutive traversal times, so the maximum absolute error occurs at a traversal time.
The resulting reparameterization therefore has height error at most $E+\eta$.
Since $\eta>0$ is arbitrary and every strictly increasing reparameterization has error at least $E$, we obtain $E_e=E$.

To compute $E$, one pass through the route vertices suffices to find the maximum distance to the segment and the largest height drop, using a running maximum for the latter.
Each sweep, the check for ties, and the perturbation take constant time per vertex.
The total running time is therefore $O(k)$.
\section{Proof of \cref{thm-edge-distance}}
\label[appendix]{app-edge-distance}

Recall that $e,e'$ are closed edges with lower heights $t,t'$, respectively, and
\[
    \Delta(h,h')=d_f(e(h),e'(h'))
\]
is defined on $Q=[t,t+1]\times[t',t'+1]$.
We show that $\Delta$ is affine on each triangle obtained by cutting $Q$ along $\ell^+$ and, if $t=t'$, along $\ell^-$.

\begin{figure}[t]
    \centering
    \begin{tikzpicture}[scale=1.1]
        \fill[orange!8] (0,0)--(0,3)--(3,0)--cycle;
        \fill[blue!8] (0,3)--(3,3)--(3,0)--cycle;

        \draw[thick] (0,0) rectangle (3,3);
        \draw[blue,thick] (0,3)--(3,0)
            node[midway,sloped,above]
            {\scriptsize $h+h'=t+t'+1$};

        \node at (1.1,0.5) {\scriptsize $h+h'<t+t'+1$};
        \node at (1.9,2.6) {\scriptsize $h+h'>t+t'+1$};

        \node[below] at (0,0) {$t$};
        \node[below] at (3,0) {$t+1$};
        \node[left] at (0,0) {$t'$};
        \node[left] at (0,3) {$t'+1$};

        \node[below] at (1.5,-0.25) {$h$};
        \node[left] at (-0.25,1.5) {$h'$};

        \foreach \p in {(0,0),(0,3),(3,0),(3,3)}
            \fill \p circle (1.5pt);
    \end{tikzpicture}
    \caption{
        The only line of the form $h+h'=k$, with $k\in\mathbb{Z}$, intersecting the interior of $Q$ is $\ell^+$ (Here, $t\neq t'$).
    }
    \label{fig-switching-line}
\end{figure}
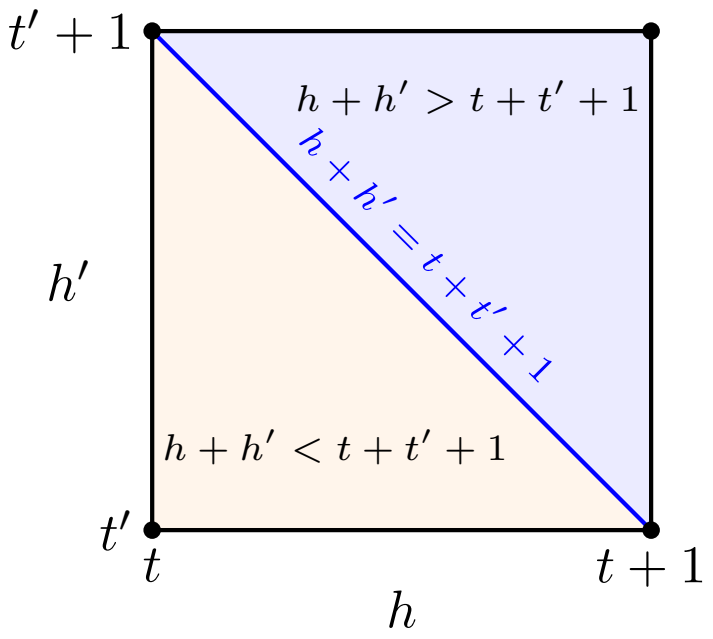

\begin{proof}
First consider the interior of $Q$, so that
\[
    t<h<t+1,\qquad t'<h'<t'+1.
\]
In particular, $h,h'\notin\mathbb{Z}$, and the points $p=e(h)$ and $p'=e'(h')$ lie in the interiors of their respective edges.

Consider the region $h<h'$.
The simple paths connecting $p$ and $p'$ and the vertex sequences they pass through do not depend on $(h,h')$. 
Since the vertex heights are integers, the relative order of $h,h'$ and the vertex heights is also fixed.
Consequently, the height range of each such path is given by a fixed affine expression of one of the four forms
\[
    h'-h,\qquad M-h,\qquad h'-m,\qquad M-m,
\]
where $m,M\in\mathbb{Z}$ are the minimum and maximum vertex heights along the path.

The distance $\Delta$ is the minimum over these path ranges.
If a path with height range $h'-h$ exists, it is already minimal, since every connecting path contains both $p$ and $p'$.
Otherwise, it suffices to compare expressions of the remaining three forms.

Expressions of the same form differ only by an integer constant, so their relative order is independent of $h,h'$.
For expressions of different forms, the possible equalities are
\[
\begin{aligned}
    M_1-h=h'-m_2
        &\iff h+h'=M_1+m_2,\\
    M_1-h=M_2-m_2
        &\iff h=M_1-M_2+m_2,\\
    h'-m_1=M_2-m_2
        &\iff h'=M_2-m_2+m_1.
\end{aligned}
\]
All right-hand sides are integers.
Since $h,h'\notin\mathbb{Z}$, the last two equalities cannot hold in the interior of $Q$.
Thus, the minimizing expression can change only along a line of the form
\[
    h+h'=k,\qquad k\in\mathbb{Z}.
\]

Adding the inequalities defining the interior of $Q$ gives
\[
    t+t'<h+h'<t+t'+2.
\]
The only integer strictly between $t+t'$ and $t+t'+2$ is $t+t'+1$.
Hence, the only possible switching line in the interior of $Q$ is
\[
    \ell^+\colon h+h'=t+t'+1.
\]
See Figure~\ref{fig-switching-line}.

The case $h>h'$ follows by exchanging the roles of $p$ and $p'$.
The ordering of the two heights changes along
\[
    \ell^-\colon h=h',
\]
which intersects the interior of $Q$ only when $t=t'$.

Therefore, $\Delta$ is affine on each open triangle obtained by cutting $Q$ along $\ell^+$ and, when $t=t'$, along $\ell^-$.
By continuity of $d_f$, this extends to the corresponding closed triangles.

An affine function on a triangle is determined by its values at the three vertices.
Consequently, $\Delta$ is determined by its values at the four corners of $Q$, together with its value at the center when $t=t'$.
\end{proof}

\section{Proof of \cref{thm-exact-distortion}}
\label[appendix]{app-line-box}
\begin{proof}
By \cref{thm-edge-distance}, we know that the affine expression of $d_f$ can change only along the lines
$h=h'$ and $h+h'=k$, with $k\in\mathbb{Z}$ (similarly for $d_g$).
Substituting the heights of the points along $A$ and $B$ gives the lines in $\mathcal{L}(A,B)$.
Equations that are identically true or false, which can arise when both height functions are constant, are discarded.
The corresponding distance is then constant on $[0,1]^2$ and defines no switching line.

For each sum or difference, let $[i,i+1]$ and $[j,j+1]$ be the grid intervals containing the two height ranges.
The sum then lies in $[i+j,i+j+2]$, and the difference lies in $[i-j-1,i-j+1]$.
Each interval contains a single integer between its endpoints.
Only the middle integer of each interval can give a switching line through the interior of the parameter square.
This gives at most one line per expression and at most four in total.
When both coordinates traverse entire edges, the corresponding lines are diagonals of the parameter square.
For proper sub-intervals of edges, these lines may instead intersect the sides away from the corners, as shown in \cref{fig-exact-distortion}.

The arrangement of these lines partitions $[0,1]^2$ into convex polygonal cells, each given by the intersection of the square with a collection of half-planes.
On each cell, both distance functions are affine, and so is $\Lambda$; hence its maximum and minimum are attained at vertices of the cell.
Therefore, $|\Lambda|$ attains its maximum at a vertex of a cell.

There are three types of vertices:
the four corners of the square,
at most $2\cdot 4=8$ intersections of the lines with its boundary,
and at most $\binom{4}{2}=6$ pairwise intersections of the lines in its interior.
Hence, the maximum is attained at one of at most $4+2\cdot 4+\binom{4}{2}=18$ candidate points.
\end{proof}
\section{Skipping Segment Pairs}
\label[appendix]{app-skipping-pairs}

Let $\varepsilon_\Phi=\lVert f-g\circ\Phi\rVert_\infty$ and
$\varepsilon_\Psi=\lVert g-f\circ\Psi\rVert_\infty$ denote the height errors.
Define the round-trip errors
\[
r(p)=d_f(p,\Psi(\Phi(p))),\qquad
r'(q)=d_g(q,\Phi(\Psi(q))).
\]
We use these errors to bound the distance discrepancy between
pairs of points in $C(\Phi,\Psi)$.

\begin{theorem}
\label{thm-round-trip-bounds}
For all $p,p'\in |F|$ and $q,q'\in |G|$,
\begin{align*}
-2\varepsilon_\Phi
&\leq d_f(p,p')-d_g(\Phi(p),\Phi(p'))
\leq r(p)+r(p')+2\varepsilon_\Psi,\\
-2\varepsilon_\Phi-r'(q)
&\leq d_f(p,\Psi(q))-d_g(\Phi(p),q)
\leq r(p)+2\varepsilon_\Psi,\\
-r'(q)-r'(q')-2\varepsilon_\Phi
&\leq d_f(\Psi(q),\Psi(q'))-d_g(q,q')
\leq 2\varepsilon_\Psi.
\end{align*}
\end{theorem}

\begin{proof}
Since $\Phi$ is continuous and moves every point in height
by at most $\varepsilon_\Phi$, the image of a path under
$\Phi$ has height range at most that of the original path
plus $2\varepsilon_\Phi$.
Consequently,
\[
d_g(\Phi(p),\Phi(p'))
\leq d_f(p,p')+2\varepsilon_\Phi.
\]
Similarly,
\[
d_f(\Psi(q),\Psi(q'))
\leq d_g(q,q')+2\varepsilon_\Psi.
\]

By the triangle inequality,
\begin{align*}
d_f(p,p')
&\leq r(p)+d_f(\Psi(\Phi(p)),\Psi(\Phi(p')))+r(p')\\
&\leq r(p)+d_g(\Phi(p),\Phi(p'))
      +2\varepsilon_\Psi+r(p').
\end{align*}
This proves the first pair of inequalities.
The third follows by exchanging the roles of $F$ and $G$.

For the mixed pair, we similarly obtain
\begin{align*}
d_f(p,\Psi(q))
&\leq r(p)+d_f(\Psi(\Phi(p)),\Psi(q))\\
&\leq r(p)+d_g(\Phi(p),q)+2\varepsilon_\Psi,
\end{align*}
and
\begin{align*}
d_g(\Phi(p),q)
&\leq d_g(\Phi(p),\Phi(\Psi(q)))+r'(q)\\
&\leq d_f(p,\Psi(q))+2\varepsilon_\Phi+r'(q).
\end{align*}
Rearranging gives the second pair of inequalities.
\end{proof}

\paragraph*{Segment bounds.}
For each segment $A$ of $C(\Phi,\Psi)$, define
\[
\bar r(A)=
\begin{cases}
\displaystyle\max_{\sigma\in[0,1]}r(p_A(\sigma)),
& A\text{ from }\Phi,\\
\displaystyle\max_{\sigma\in[0,1]}r'(q_A(\sigma)),
& A\text{ from }\Psi.
\end{cases}
\]
To compute $\bar r(A)$ exactly, we subdivide the segment
at the preimages of the breakpoints of the second map
in the composition.
On each resulting piece, both the source point and its
round-trip image vary affinely along individual edges
or remain fixed.
By \cref{thm-edge-distance}, the round-trip error is
piecewise affine, and its maximum is attained at a
piece endpoint or an intersection with a switching line.

By \cref{thm-round-trip-bounds}, an upper bound $U(A,B)$
on $|\Lambda|$ over a pair of segments is given by
\[
U(A,B)=
\begin{cases}
\max\{2\varepsilon_\Phi,
\bar r(A)+\bar r(B)+2\varepsilon_\Psi\},
& A,B\text{ from }\Phi,\\
\max\{2\varepsilon_\Phi+\bar r(B),
\bar r(A)+2\varepsilon_\Psi\},
& A\text{ from }\Phi,\ B\text{ from }\Psi,\\
\max\{\bar r(A)+\bar r(B)+2\varepsilon_\Phi,
2\varepsilon_\Psi\},
& A,B\text{ from }\Psi.
\end{cases}
\]
The bound for the remaining ordering follows from
$U(A,B)=U(B,A)$.

If $U(A,B)\leq 2D$, where $D$ is the largest distortion
found so far, the pair $(A,B)$ cannot improve the
current maximum.

\paragraph*{Pruning algorithm.}
Let $\mathcal C_\Phi$ and $\mathcal C_\Psi$ denote the
collections of segments originating from $\Phi$ and
$\Psi$, respectively.
We sort each collection by decreasing $\bar r$.
For a fixed segment $A$, the bound $U(A,B)$ is
non-increasing as we traverse either sorted collection.
Thus, once $U(A,B)\leq 2D$, all remaining pairs in
that traversal can be skipped.

\begin{algorithm}
\caption{Exact computation of functional distortion with pruning}
\label{alg-pruned-distortion}
\begin{algorithmic}[1]
\Require FD maps $\Phi,\Psi$
\State Compute the connectivity tables of $F$ and $G$
\State Construct $\mathcal C_\Phi$ and $\mathcal C_\Psi$
\State Compute the height errors $\varepsilon_\Phi,\varepsilon_\Psi$
\State Compute $\bar r(A)$ for every segment $A$
\State Sort $\mathcal C_\Phi$ and $\mathcal C_\Psi$
       by decreasing $\bar r$
\State $D\gets 0$
\For{$(X,Y)\in\{(\Phi,\Phi),(\Phi,\Psi),(\Psi,\Psi)\}$}
    \For{each segment $A$ in $\mathcal C_X$}
        \For{each segment $B$ in $\mathcal C_Y$ in sorted order}
            \If{$X=Y$ and $B$ precedes $A$}
                \State \textbf{continue}
            \EndIf
            \If{$U(A,B)\leq 2D$}
                \State \textbf{break}
            \EndIf
            \State Compute the candidate points using
                   \cref{thm-exact-distortion}
            \State $D\gets\max\{D,\frac12\max|\Lambda|\}$
                   over the candidate points
        \EndFor
    \EndFor
\EndFor
\State \Return $\max\{D,\varepsilon_\Phi,\varepsilon_\Psi\}$
       and a witness
\end{algorithmic}
\end{algorithm}

\paragraph*{Correctness.}
Algorithm~\ref{alg-pruned-distortion} considers each
unordered pair of segments at most once.
Every skipped pair satisfies $U(A,B)\leq 2D$ at the
time it is discarded.
Since $D$ is non-decreasing throughout the algorithm,
no skipped pair can exceed the final value of $D$.
Hence, the pruning algorithm computes the same
functional distortion as
Algorithm~\ref{alg-exact-distortion}.
A witness is maintained whenever the current maximum
is updated, with a height-error witness used when the
functional distortion is attained by a height error.
\section{Derivation of \cref{sec-pipeline-complexity}}
\label[appendix]{app-complexity}

We count arithmetic operations and comparisons at unit cost, without accounting for bit complexity.
Our implementation uses exact rational arithmetic for distance evaluations, candidate intersections, and comparisons in grid units.

\subparagraph{Recovering admissible sets.}
We recover the admissible sets by computing the connected components of the corresponding slices.
Since each vertex and edge appears in at most $O(n)$ slices, this takes $O(nN)$ time.

\subparagraph{Map construction.}
We analyze the construction without the additional path selection and vertex refinement heuristics used in our implementation.
Choosing the image of a vertex requires scanning its admissible set, which takes $O(W)$ time.
For each edge $e=uv$, we choose a hand-off vertex $w_e\in A_e$ and find two paths: one from $\Phi(u)$ to $w_e$ within $A_u$, and another from $w_e$ to $\Phi(v)$ within $A_v$.
Each path can be found using a breadth-first search in $O(W)$ time.
The resulting route has $O(W)$ pieces, and its reparameterization takes linear time in the route length.
Thus, constructing both maps takes $O(NW)$ time and produces $P=O(NW)$ segments.
The default implementation additionally searches over height windows to minimize route span and refines vertex choices by coordinate descent, stopping when no choices change or after eight sweeps.
These optional heuristics aim to improve the quality of the constructed maps, while the stated complexity bounds apply to the basic construction.

\subparagraph{Connectivity tables.}
For each lower height $a$, we perform a union--find sweep in increasing order of height.
When two components merge, we record the smallest upper height at which their vertex pairs become connected.
Since each vertex pair is recorded at most once per sweep, constructing the tables takes $O(HN^2)$ time and space.
Each distance query examines at most $H$ lower heights and a constant number of edge endpoint pairs, taking $O(H)$ time with direct table indexing.

\subparagraph{Edge-pair distances.}
By \cref{thm-edge-distance}, the distance function for each edge pair is determined by its four corner values and, when the edges lie at the same height interval, its center value.
Using the connectivity tables, these values can be computed in $O(H)$ time per edge pair.
Since there are $O(N^2)$ edge pairs, this takes $O(HN^2)$ time and $O(N^2)$ additional space.
Subsequent distance queries are answered in $O(1)$ time by affine interpolation.

\subparagraph{Functional distortion.}
The height errors are evaluated at the endpoints of all pieces in $O(P)$ time.
By \cref{thm-exact-distortion}, each of the $\binom{P+1}{2}$ segment pairs requires at most $18$ candidate evaluations.
Since each distance query now takes $O(1)$ time, computing the distortion term takes $O(P^2)$ time.

Combining these costs and substituting $P=O(NW)$ gives the total running time
\[
O(nN+HN^2+N^2W^2).
\]
\section{Experimental Running Times}
\label[appendix]{app-experiment-timing}

We report the running times for the two families of mapper graphs described in \cref{sec-experiments}.
For the torus--line pairs, $h$ is the height of the loop in $T_h$ (\cref{sec-experiments}) and for the tight-bound pairs, $T$ determines the truncation of the tails, so that both graphs span heights $[-T,T]$.
For each pair, we record the interleaving parameter $n$, graph size $N$, maximum number of height levels $H$, and number of segments $P$ in $C(\Phi,\Psi)$.
We measure the time required to compute the interleaving, construct the FD maps, and evaluate their functional distortion.
The construction time includes recovering the admissible sets and applying the default construction heuristics.
The evaluation time includes the preprocessing for pruning, for which we separately report the time spent computing round-trip errors.
All reported times are medians over three runs using the CBC ILP solver \cite{CBC} (single-threaded) on a MacBook Pro with an M2 Pro chip.

As shown in \cref{tab-experiment-timing}, constructing and evaluating the FD maps takes substantially less time than computing the interleaving for these examples.
Pruning avoids evaluating a large fraction of segment pairs with a small pre-processing cost.
While these results illustrate the effectiveness of pruning on the tested examples, its performance may vary across graph pairs.
A more systematic evaluation on larger and more diverse mapper graphs is left for future work.

\begin{table}[!ht]
\centering
\caption{Graph sizes and running times (in seconds) for the two examples in \cref{sec-experiments}.
Pruning pre-processing is included in the evaluation time.
The last column reports the percentage of unordered segment pairs skipped.}
\label{tab-experiment-timing}
\small
\setlength{\tabcolsep}{4pt}
\begin{tabular}{lrrrrrrrrr}
\hline
Example & $n$ & $N$ & $H$ & $P$ & Interleaving & Construction & Evaluation & Round-trip & Skipped \\
\hline
Torus--line ($h=2$)  & 1 & 21 & 5  & 10 & 0.086 & 0.010 & 0.003 & 0.001 & 90.9\% \\
Torus--line ($h=3$)  & 1 & 27 & 6  & 13 & 0.092 & 0.013 & 0.004 & 0.001 & 89.0\% \\
Torus--line ($h=4$)  & 1 & 33 & 7  & 16 & 0.113 & 0.015 & 0.005 & 0.002 & 91.9\% \\
Torus--line ($h=5$)  & 2 & 39 & 8  & 19 & 0.250 & 0.028 & 0.008 & 0.002 & 91.1\% \\
Torus--line ($h=6$)  & 2 & 45 & 9  & 22 & 0.277 & 0.032 & 0.008 & 0.002 & 92.5\% \\
Torus--line ($h=7$)  & 2 & 51 & 10 & 25 & 0.314 & 0.034 & 0.012 & 0.003 & 91.7\% \\
Torus--line ($h=8$)  & 2 & 57 & 11 & 28 & 0.344 & 0.037 & 0.012 & 0.003 & 93.1\% \\
Torus--line ($h=9$)  & 3 & 63 & 12 & 31 & 0.921 & 0.060 & 0.017 & 0.004 & 92.3\% \\
Torus--line ($h=10$) & 3 & 69 & 13 & 34 & 1.005 & 0.064 & 0.018 & 0.004 & 93.3\% \\
Torus--line ($h=11$) & 3 & 75 & 14 & 37 & 1.098 & 0.068 & 0.022 & 0.004 & 92.6\% \\
Torus--line ($h=12$) & 3 & 81 & 15 & 40 & 1.254 & 0.070 & 0.023 & 0.005 & 93.5\% \\
\hline
Tight-bound ($T=7$) & 1 & 118 & 15 & 70 & 0.569 & 0.052 & 0.055 & 0.011 & 95.4\% \\
Tight-bound ($T=9$) & 1 & 150 & 19 & 86 & 0.842 & 0.063 & 0.058 & 0.013 & 97.1\% \\
\hline
\end{tabular}
\end{table}

\end{document}